\documentclass[10pt]{article}
\usepackage{authblk}
\usepackage[numbers]{natbib}

\usepackage{mathtools}
\usepackage{amsthm}
\usepackage{amssymb}
\usepackage{amsbsy}
\usepackage{amsfonts}
\usepackage{amscd}
\usepackage{mathrsfs}
\usepackage{bm}
\usepackage{breqn}
\usepackage{empheq}
\usepackage{euscript}
\usepackage{upgreek}
\usepackage{accents}
\usepackage[minimal]{yhmath}
\usepackage{dutchcal}

\usepackage{xcolor}
\usepackage{soul}
\usepackage{enumerate}
\usepackage{enumitem}
\usepackage{rotating}
\usepackage{ftnxtra}
\usepackage{fnpos}
\usepackage[titletoc,toc,title]{appendix}
\usepackage{setspace}
\usepackage{multirow}
\usepackage{float}

\usepackage{graphicx}
\usepackage{epstopdf}
\usepackage{pstool}
\usepackage{psfrag}
\DeclareGraphicsExtensions{.pdf,.png,.jpg,.eps}

\usepackage{caption}
\usepackage{subcaption}
\usepackage{tikz}
\usetikzlibrary{positioning,arrows.meta,calc}

\usepackage{hyperref}
\hypersetup{
	colorlinks=true,
	linkcolor=blue,
	citecolor=blue
}
\usepackage{cleveref}

\numberwithin{equation}{section}

\theoremstyle{plain}
\newtheorem{thm}{Theorem}[section]

\newtheorem{prop}[thm]{Proposition}
\newtheorem*{prop*}{Proposition}

\theoremstyle{definition}

\DeclareMathAlphabet{\mathpzc}{OT1}{pzc}{m}{it}

\DeclarePairedDelimiter\abs{\lvert}{\rvert}

\makeatletter
\newsavebox{\@brx}
\newcommand{\llangle}[1][]{\savebox{\@brx}{\(\m@th{#1\langle}\)}\mathopen{\copy\@brx\mkern2mu\kern-0.9\wd\@brx\usebox{\@brx}}}
\newcommand{\rrangle}[1][]{\savebox{\@brx}{\(\m@th{#1\rangle}\)}\mathclose{\copy\@brx\mkern2mu\kern-0.9\wd\@brx\usebox{\@brx}}}
\let\oldabs\abs
\def\abs{\@ifstar{\oldabs}{\oldabs*}}
\makeatother

\newcommand{\dd}{\mathrm{d}}

\newcommand{\diver}{\operatorname{div}}

\newcommand{\Grad}{\operatorname{Grad}}
\newcommand{\grad}{\operatorname{grad}}

\newcommand{\sym}{\operatorname{sym}}

\newcommand{\tr}{\operatorname{tr}}

\begin{document}

\title{\textbf{
Nonlinear Odd Elasticity
}}

\author[1]{Tom\'as Gillanders\thanks{E-mail: tomas.gillanders@maths.ox.ac.uk}}
\author[2,3]{Arash Yavari\thanks{E-mail: arash.yavari@ce.gatech.edu}}
\author[1]{Alain Goriely\thanks{E-mail: alain.goriely@maths.ox.ac.uk}}

\affil[1]{\small \textit{Mathematical Institute, University of Oxford, Oxford, UK}}
\affil[2]{\small \textit{School of Civil and Environmental Engineering, Georgia Institute of Technology, Atlanta, GA 30332, USA}}
\affil[3]{\small \textit{The George W. Woodruff School of Mechanical Engineering, Georgia Institute of Technology, Atlanta, GA 30332, USA}}

\date{\today}

\maketitle

\begin{abstract}
\noindent
Odd elasticity is a recent proposal for a linear theory of elasticity in which the elastic modulus tensor may not possess the major symmetry of the elastic tensor associated with a strain-energy density. It has been presented as a  new way to model systems with  active components separate from the classical theory of elasticity. Here, we extend the traditional framework of odd elasticity to a full \textit{nonlinear} theory by first showing that odd elasticity is  a direct reduction of the general equations of elasticity. Indeed, odd elasticity is obtained as a \textit{linear} reduction of Cauchy elasticity with body torques. The general framework of nonlinear odd elasticity is therefore provided by Cauchy elasticity, in which material response to deformation is defined by how it does work through a deformation, via the \textit{stress-work 1-form}, generalizing the notion of strain-energy density. Hence, its linear reduction does not have major symmetry, in general. In the absence of body torques the angular momentum balance forces the Cauchy stress to be symmetric and prevents stress from doing work against local rigid rotations. A material with the odd-elastic left-minor asymmetry therefore can be obtained from classical Cauchy elasticity by the  addition of body torques linear in the strains. Further, we show that the nonlinear theory of Cauchy elasticity allows for effects that are not possible in odd elasticity such as three-dimensional isotropic odd materials for which we obtain the first obstruction to hyper-elasticity in the form of a single parameter at lowest order in the small strains expansion. The connection with non-vanishing work in a strain cycle and  the geometric Berry phase are also described. Therefore, a full theoretical framework for the proper generalization of odd elasticity to nonlinear odd elasticity based on fundamental mechanical principles is obtained.
\end{abstract}

\tableofcontents
\section{Introduction}
Active solids have recently emerged as a major area of research in soft matter physics, mechanics, and materials science as they exhibit mechanical responses that do not occur typically in passive systems. The hallmark of these systems is that they can consume and dissipate energy at the microscopic scale, henceforth called the \textit{microstructure}. This energy can be used to develop forces and torques within the system that are balanced by changes in stresses and strains. It leads to phenomena such as spontaneous motion, self-sustained oscillations, and unconventional elastic responses. 

In particular, planar active solids are attractive from both a theoretical and an experimental perspective. An experimental paradigm for such systems is mechanically driven lattices or spinners where different small units can be programmed to respond to loads \cite{Veenstra2025,Tiwari2026}. These systems can then be homogenized as continua, leading to overall effective constitutive models that differ from  the ones used to describe traditional passive elastic systems. 
Within this research field, ``odd elasticity" was introduced as a  constitutive theory for some active elastic solids appearing in experiments. In this approach, active mechanisms are formally integrated within the constitutive law and, as a consequence, the stresses do not derive from a potential \cite{Scheibner2020}. 

Before we proceed it is important to recall that in much of the physics literature, greatly influenced by the presentation of Landau and Lifshitz in \textit{Theory of Elasticity} \cite{LandauLifshitz1986}, elasticity is largely identified with isotropic linear elasticity without body torques and with stresses obtained from an elastic potential. In continuum mechanics, however, \textit{elasticity} is understood as  a considerably broader class of constitutive theories: in its general formulation, no particular material symmetry group is prescribed, the stress--deformation relation need not be linear, body torques are included, and the existence of a strain-energy potential is not assumed \cite{Ogden1997,TruesdellNoll2004NonlinearFieldTheories}. In this general constitutive theory,  commonly referred to as \textit{Cauchy elasticity},  the stress is prescribed directly as a function of the deformation, whereas the important subclass for which the stress derives from a strain-energy density is called \textit{hyperelasticity}, or \textit{Green elasticity}, in recognition of Green's introduction of the strain-energy formulation (see historical account in Sec.\ref{sec:history}). Previous discussion on nonlinear odd elasticity include the general covariant theory of nonlinear Cauchy elasticity by Yavari and Goriely~\cite{YavariGoriely2025}, and a bifurcation study of odd elasticity at finite deformation by  Zhao and Haas~\cite{ZhaoHaas2026}.

Here, we first review key features of odd elasticity before developing a general theory of nonlinear active solids based on Cauchy elasticity. We then show that odd elasticity is a natural reduction of the general theory and that non-hyperelasticity in isotropic Cauchy materials appears at second-order in the strains through a single parameters. We argue that Cauchy elasticity is the natural framework for nonlinear odd elasticity and a perfect setting to understand and model active behaviors.

\section{Odd elasticity}

\subsection{Classical linear elasticity}
In the theory of linear elasticity in $d$ dimensions (taken to be two or three), one considers the position of a material point $\mathbf{x}=(x_1,\ldots,x_d)$ in a reference configuration and  $\mathbf{x}'=(x'_1,\ldots,x'_d)$ its position after deformation. In the small-deformation theory, the motion is written as $x'_i=x_i+u_i(\mathbf{x},t)$, where $\mathbf{u}$ is the \textit{displacement field} (all indices run from $1$ to $d$). The fundamental assumption underlying the infinitesimal theory is that the displacement gradients are small, $ \left|u_{i,j}\right|\ll 1,$
so that terms quadratic and higher order in the displacement gradient may be neglected for small deformations (a comma here indicates partial differentiation with respect to $x_i$ and summation over repeated indices is assumed). In particular, the central object to describe strains,  \textit{the infinitesimal strain tensor}, neglects quadratic terms in the displacement gradients and reads:
\begin{equation}
    \varepsilon_{ij}
    =
    \frac{1}{2}
    \left(
        u_{i,j}
        +
        u_{j,i}
    \right)\,.
    \label{eq:infinitesimal-strain}
\end{equation}
The local balance of linear momentum in the deformed body is then given by Cauchy's equation
\begin{equation}
    \rho \ddot{u}_i
    =
    \sigma_{ij,j}
    +
    \rho b_i\,,
    \label{eq:cauchy-linear-momentum}
\end{equation}
where $\rho$ is the mass density, $\mathbf{b}$ is the body force per unit mass, and $\sigma_{ij,j}$ is the force density generated by the Cauchy stress $\sigma_{ij}$. In the quasi-static limit this reduces to $\sigma_{ij,j}+\rho b_i=0$. These balance equations are independent of the particular elastic material under consideration; the material response enters through the constitutive relation specifying the stress in terms of the strains.

The constitutive assumption in the theory of linear elasticity is a relation between the Cauchy stress tensor $\boldsymbol{\sigma}$ and the infinitesimal strain tensor $\boldsymbol{\varepsilon}$ given by
\begin{equation}
    \sigma_{ij}
    =
    \mathbb{C}_{ijkl}\,\varepsilon_{kl}\,,
    \label{eq:odd-linear-law}
\end{equation}
where $\mathbb{C}_{ijkl}$ is the fourth-order \textit{elasticity tensor}. The Cauchy stress tensor $\boldsymbol{\sigma}$ is associated with tractions in the current configuration, that is, the force per unit \textit{deformed} area transmitted across an internal surface by one part of the body onto another.

The $d^4$ components of the elasticity tensor are not independent owing to the symmetry of the infinitesimal strain tensor. In  the absence of body torques, the Cauchy stress tensor is also symmetric. In this case, these two conditions imply that the elasticity tensor components $\mathbb C_{ijkl}$  satisfy the \emph{minor symmetries}, namely
\begin{equation}
    \mathbb C_{ijkl}=\mathbb C_{jikl}\,,
    \qquad
    \mathbb C_{ijkl}=\mathbb C_{ijlk}\,.
    \label{eq:minor-symmetry}
\end{equation}
Further, if the stresses derive from a strain-energy density, the elasticity tensor satisfies the \emph{major symmetries} 
\begin{equation}
    \mathbb C_{ijkl}=\mathbb C_{klij}\,.
    \label{eq:major-symmetry}
\end{equation}
In dimensions $d\geq2$, invariance under the  orthogonal group (isotropy), together with right-minor symmetry, restricts the elasticity tensor to two parameters. For instance, using the Lam\'e parametrization, one can write
\begin{equation}\label{lame}
   \mathbb  C_{ijkl}
    =
    \lambda\,\delta_{ij}\delta_{kl}
    +
    \mu
    \left(
        \delta_{ik}\delta_{jl}
        +
        \delta_{il}\delta_{jk}
    \right)\,,
\end{equation}
where $\lambda$ and $\mu$ are the \textit{Lam\'e moduli}. 

\subsection{Odd elasticity}
The main idea of odd elasticity is to retain the general linear constitutive relation~\eqref{eq:odd-linear-law} without imposing the major symmetry on $\mathbb C_{ijkl}$. An important consequence is that the incremental stress work
\begin{equation}
    \delta W=\sigma_{ij}\,\delta \varepsilon_{ij}
\end{equation}
is not, in general, the differential of a quadratic strain energy. In this case, the stress can therefore generate non-zero work over closed loops in strain space \cite{Scheibner2020,Braverman2021,Chen2020}.

As stated above, if we focus on isotropic materials, in any dimension, an isotropic fourth-order elasticity tensor with the right-minor symmetry necessarily has the Lam\'e form \eqref{lame} with only two free parameters, and therefore automatically possesses major and left-minor symmetries, as shown in Appendix~\ref{app:odd-isotropy}.

The theory of odd elasticity only enforces rotational invariance not full isotropy. Hence,  the relevant symmetry class is \textit{hemitropy}: invariance under proper rotations. More general anisotropic odd-elastic laws are also possible.  We make these statements precise in Section~\ref{sec:three-dimensional-cauchy}. Furthermore, while isotropy restricts the form of the constitutive law to that derived from a strain-energy density in the linear case (by virtue of necessary major symmetry), this conclusion does not extend to nonlinear Cauchy elasticity, as shown in Section~\ref{sec:three-dimensional-cauchy}.

The theory of planar hemitropic odd elasticity posits the following four-parameter form of the elasticity tensor:
\begin{equation}\label{odd}
{\mathbb C}^{\text o}_{ijkl}
=
\lambda\,\delta_{ij}\delta_{kl}
+
\mu\left(
\delta_{ik}\delta_{jl}
+
\delta_{il}\delta_{jk}
\right)
+
\underbrace{A\,\epsilon_{ij}\delta_{kl}}_{\text{Dilation--Torque}}
+
\underbrace{\frac{K}{2}
\left(
\epsilon_{ik}\delta_{jl}
+
\epsilon_{il}\delta_{jk}
+
\epsilon_{jk}\delta_{il}
+
\epsilon_{jl}\delta_{ik}
\right),}_{\text{Odd Shear}}
\end{equation}
where $\epsilon_{jk}$ is the antisymmetric Levi-Civita symbol with $\epsilon_{12}=1=-\epsilon_{21}$ and $\epsilon_{11}=\epsilon_{22}=0$.

In engineered systems,  such a response can be implemented through active bonds, hinges, or programmable feedback. Upon homogenization (coarse-graining), these discrete systems produce the hemitropic constitutive law \eqref{odd}.

A particularly direct realization is provided by the beautiful centimeter-scale active lattices of Veenstra et al.~\cite{Veenstra2025}, in which non-reciprocal angular couplings between neighboring units generate a macroscopic odd elastic response that is measured under compression, shear, and impact. 

A biological realization is provided by living chiral crystals~\cite{Tan2022}. In this system, thousands of self-spinning starfish embryos assemble at a fluid interface into approximately hexagonal two-dimensional crystals that display persistent chiral displacement waves, shear cycles and non-equilibrium phase-space currents. The transverse hydrodynamic interactions generated by the spinning embryos provide a microscopic source of what the authors refer to as `non-reciprocity' (see below), and the observed coupling of longitudinal and transverse deformation modes is well described phenomenologically by \eqref{odd}. 

To understand the respective contributions of these two terms,  we consider two simple extreme situations.
\subsection{Even odd elasticity}
An especially important experimental regime is obtained when $A=0$ and $K\neq0$. In this case the Cauchy stress remains symmetric, but the two independent shear modes are coupled non-reciprocally: the odd contribution to the shear stress has principal axes rotated by $\pi/4$ relative to those of the strain, with the sense fixed by the sign of $K$. Scheibner et al.~\cite{Scheibner2020} showed microscopically that a honeycomb lattice with appropriately chosen nearest- and next-nearest-neighbor active interactions can be modeled by \eqref{odd} with $A=0$. More recently, Veenstra et al.~\cite{Veenstra2025} realized this regime experimentally in two-dimensional programmable lattices. Because their active elements provide no net source of angular momentum, the continuum coefficient $A$ vanishes, while the measured odd shear modulus $K$ is non-zero. Under uniaxial compression the lattice consequently develops a transverse shear, and the measured odd ratio agrees with the continuum prediction based on $K/\mu$. The converse coupling, transverse shear giving rise to normal stresses, has been attributed to a \textit{``hallmark of odd elasticity''}~\cite{binyshMoreLessUnpercolated2026}.  However, such a coupling between shear strains and normal stresses is in fact a typical feature of isotropic solid in finite simple shear, generally hidden from the linear regimes, as shown in Section~\ref{sec:three-dimensional-cauchy}.

\subsection{Odd odd elasticity}

The complementary coefficient $A$ describes a physically different effect: isotropic dilation or compression generates an antisymmetric (odd) stress and hence a local torque density. Experiments on magnetically driven colloidal spinners provide  evidence for this type of dilation-rotation coupling. Bililign et al.~\cite{Bililign2022} observed dense two-dimensional crystals of spinning colloids in which transverse interparticle forces generate both an odd shear response and a dilation-induced counter-rotational stress; in their continuum description the latter is represented by a modulus coupling dilation to rotational stress  analogous to the $A$-term in the hemitropic constitutive law. 

More recent confined-spinner experiments by Tiwari et al.~\cite{Tiwari2026} similarly show that chiral driving produces parity-odd radial stresses: depending on the relative handedness of particle spin and collective azimuthal flow, the same active material undergoes either compression or dilation, eventually producing a re-entrant melting transition. 

 It should be stressed, however, that this is a reduced description of the experimentally observed coupling rather than a parameter regime explicitly isolated in those experiments: the spinner models generally retain an odd shear modulus and additional spin or rotational stresses. Thus, unlike the case discussed in the  previous section, we do not have currently  experiments cited that isolate the effect of $A$ with $K=0$.

\subsection{What is reciprocity?}

A source of confusion in the literature is the fashionable term ``non-reciprocity'', which has sometimes been (wrongly) interpreted as a failure of Newton's third law. In odd elasticity, the relevant non-reciprocity concerns the constitutive response between deformation modes. Let us introduce the two traceless symmetric strain coordinates and their work-conjugate stresses by
\begin{equation}
\begin{aligned}
&e_1=\varepsilon_{11}-\varepsilon_{22},&& e_2=2\varepsilon_{12}\,,
\\
&s_1=\frac12(\sigma_{11}-\sigma_{22}),&&
s_2=\tfrac12(\sigma_{12}+\sigma_{21}).
\label{eq:shear-mode-coordinates}
\end{aligned}
\end{equation}
At fixed dilation, the work against symmetric deviatoric strain is $s_1\,\dd e_1+s_2\,\dd e_2$.
When $A=0$, the constitutive law~\eqref{odd} becomes
\begin{align}
\begin{bmatrix}
s_1\\[1mm]
s_2
\end{bmatrix}
=
\begin{bmatrix}
\mu & K\\
-K & \mu
\end{bmatrix}
\begin{bmatrix}
e_1\\[1mm]
e_2
\end{bmatrix}\,.
\label{eq:shear-mode-law}
\end{align}
Thus, the first shear mode generates a stress conjugate to the second shear mode with coefficient $-K$, while the second generates a stress conjugate to the first with coefficient $K$. The two cross-responses therefore have equal magnitude and opposite sign:
\begin{align}
\frac{\partial s_1}{\partial e_2}=K,
\qquad
\frac{\partial s_2}{\partial e_1}=-K.
\label{eq:shear-cross-response}
\end{align}
This is the precise sense in which the two modes are coupled non-reciprocally. Geometrically, $\mu$ produces a stress parallel to the strain vector in the two-dimensional shear-mode space, whereas $K$ produces an \textit{orthogonal} component, which will be crucial in understanding the physics of odd materials. A quarter-turn in this modal space corresponds to a rotation by $\pi/4$ of the principal axes in physical space.

By contradiction, if there existed a strain-energy density $W(e_1,e_2)$ with $s_\alpha=\partial W/\partial e_\alpha$, equality of mixed partial derivatives would require
\begin{align}
\frac{\partial s_1}{\partial e_2}
=
\frac{\partial^2W}{\partial e_2\partial e_1}
=
\frac{\partial^2W}{\partial e_1\partial e_2}
=
\frac{\partial s_2}{\partial e_1}\,.
\label{eq:modal-integrability}
\end{align}
Equation~\eqref{eq:shear-cross-response} violates this condition whenever $K\neq0$. Equivalently, the elasticity tensor lacks major symmetry, $\mathbb C_{ijkl}\neq \mathbb C_{klij}$. This is \textit{constitutive non-reciprocity} (or, Maxwell--Betti non-reciprocity).

It must be distinguished from the action--reaction relation implicit in Cauchy's traction postulate. If $\mathbf t(\mathbf x;\mathbf n)$ is the traction on an oriented internal surface, then
\begin{align}
\mathbf t(\mathbf x;\mathbf n)
=
\boldsymbol{\sigma}(\mathbf x)\mathbf n\,,
\qquad
\mathbf t(\mathbf x;-\mathbf n)
=
-\mathbf t(\mathbf x;\mathbf n).
\label{eq:cauchy-action-reaction}
\end{align}
This relation is logically distinct from major symmetry and holds independently of whether $\boldsymbol{\sigma}$ is symmetric. This \textit{Cauchy reciprocity} is fundamental for the definition of a stress tensor and cannot be weakened.

\subsection{Where is the energy?}

The fact that there is no strain-energy density associated with the system has a direct consequence that can be observed in a closed deformation cycle $\Gamma$ in the $(e_1,e_2)$-plane. The important concept is then not energy but the work performed during deformation. In particular, following the previous example, over one cycle it is given by
\begin {align}
W_\Gamma
=
\oint_\Gamma
\left(s_1\,\text de_1+s_2\,\text de_2\right)
=
K\oint_\Gamma
\left(e_2\,\text de_1-e_1\,\text de_2\right)\,.
\end {align}
With the positive orientation convention, we have
\begin{align} \oint_\Gamma(e_1\,\dd e_2-e_2\,\dd e_1)=2\operatorname{Area}(\Gamma)\quad\Rightarrow\quad W_\Gamma=-2K\operatorname{Area}(\Gamma).\end{align} Reversal changes the sign, $W_{-\Gamma}=-W_\Gamma$, demonstrating that this stress contribution is neither conservative nor purely dissipative: the signed work changes with the orientation of the cycle.  Thus, for one orientation of the cycle, mechanical energy must be supplied to the material, whereas, for the opposite orientation the material supplies mechanical energy to its surroundings. 

In proposed and realized active lattices, the origin of the former is often explicit: for example, the active bonds of Scheibner et al.~\cite{Scheibner2020} are powered by batteries. What is not contained in the reduced odd-elastic constitutive law, however, is the complementary energetic mechanism when the cycle is reversed  and work is done on the material. 
In a complete physical system, this energy must be accounted for elsewhere: it may be irreversibly dissipated as heat, stored in an internal degree of freedom, or, for a genuinely reversible actuator, transferred back into the energy reservoir.
The prescribed law with constant odd moduli contains none of these reservoir dynamics. Consequently, if it were regarded as an exact constitutive law valid for arbitrary deformations and arbitrarily many cycles, repetition of a work-producing cycle would formally allow an unlimited amount of mechanical energy to be extracted while the material returned after every cycle to the same constitutive state. This type of reasoning led researchers in continuum mechanics to disregard such constitutive laws as they appeared non-physical, at least for passive systems.

A possible resolution is that an odd-elastic law of this type can only be an effective description over a restricted class of deformations. A physically closed theory must therefore either impose restrictions on the admissible deformations or supplement the elastic variables with internal variables describing the finite energy source, energy storage, and dissipation, so that the work produced or absorbed in every cycle is accounted for by a corresponding change elsewhere in the system.

\subsection{Can odd effects be modeled by body forces?}
\label{sec:odd-body-force}

It is well appreciated that active processes can be modeled through different effects \cite{goriely2017five}. Among others, they can enter the equations as stresses, forces, strains, fibers, or by changing the underlying metric. While some of these modeling choices are equivalent, others are fundamentally different. Here, we show that the bulk equations of two-dimensional odd elasticity can be represented equivalently as those of a regular hyperelastic material subject to an effective active body force. Consider a
two-dimensional hemitropic material described by \eqref{odd}, with constant moduli and both
$A$ and $K$ nonzero.
We decompose the stress tensor as
\begin {align}
\boldsymbol{\sigma}
=
\boldsymbol{\sigma}^{\mathrm{hyp}}
+
\boldsymbol{\sigma}^{\mathrm{act}}=
\boldsymbol{\sigma}^{\mathrm{hyp}}
+
\boldsymbol{\sigma}^{A}
+
\boldsymbol{\sigma}^{K}\,,
\end {align}
where the active stress
$\boldsymbol{\sigma}^{\mathrm{act}}$ contains the two non-hyperelastic
contributions associated with $A$ and $K$ while $\boldsymbol{\sigma}^{\mathrm{hyp}}$ contains the ordinary
hyperelastic bulk and shear contributions. We know from standard isotropic linear elasticity that the force density associated with the hyperelastic stress is 
\begin {align}
\operatorname{div}\boldsymbol{\sigma}^{\mathrm{hyp}}
=
\mu{\Delta}\mathbf{u}
+
(\lambda+\mu)\operatorname{grad}(\operatorname{div}\mathbf{u}).
\end {align}
We consider separately the two active contributions. First, consider the contribution associated with $A$. Since $\varepsilon_{kk}=
u_{k,k}=\operatorname{div}\mathbf{u}$,
we have $\sigma_{ij}^{A}=
A\epsilon_{ij}u_{k,k}.$
Introducing the planar rotation tensor
\begin {align}
\mathbf{R}
=
\begin{bmatrix}
0&1\\
-1&0
\end{bmatrix}\,,
\end {align}
this contribution may be written as
\begin {align}
\boldsymbol{\sigma}^{A}
=
A\mathbf{R}(\operatorname{div}\mathbf{u})\quad \Longrightarrow \quad \operatorname{div}\boldsymbol{\sigma}^{A}
=
A\mathbf{R}\operatorname{grad}(\operatorname{div}\mathbf{u})\,.
\end {align}
Second, the contribution associated with the odd shear modulus $K$ is
\begin {align}
\boldsymbol{\sigma}^{K}
=
K
\begin{bmatrix}
2\varepsilon_{12}
&
\varepsilon_{22}-\varepsilon_{11}
\\[1mm]
\varepsilon_{22}-\varepsilon_{11}
&
-2\varepsilon_{12}
\end{bmatrix}=
K
\begin{bmatrix}
u_{1,2}+u_{2,1}
&
u_{2,2}-u_{1,1}\\[1mm]
u_{2,2}-u_{1,1}
&
-u_{1,2}-u_{2,1}
\end{bmatrix}\,,
\end {align}
which implies that
\begin {align}
\operatorname{div}\boldsymbol{\sigma}^{K}
=
K
\begin{bmatrix}
u_{1,21}+u_{2,11}+u_{2,22}-u_{1,12}
\\[2mm]
u_{2,21}-u_{1,11}-u_{1,22}-u_{2,12}
\end{bmatrix}
=
K
\begin{bmatrix}
{\Delta}u_2\\
-{\Delta}u_1
\end{bmatrix}=
K\mathbf{R}{\Delta}\mathbf{u}\,.
\end {align}
Hence, the complete contribution of the active stress to the bulk force density is
\begin {align}
{
\operatorname{div}\boldsymbol{\sigma}^{\mathrm{act}}
=
A\mathbf{R}\operatorname{grad}(\operatorname{div}\mathbf{u})
+
K\mathbf{R}{\Delta}\mathbf{u}\,.
}
\end {align}
This last expression suggests an alternative representation of the odd
elastic terms. Indeed, we can rewrite the balance of linear momentum  to retain only the hyperelastic part in the constitutive stress and split the body forces into active and passive components: $\rho\mathbf{b}=\rho\mathbf{b}^{\mathrm{act}}+\rho\mathbf{b}^{\mathrm{pass}}$:
\begin{equation}
\begin{aligned}
\rho\ddot{\mathbf{u}}
=
\operatorname{div}\boldsymbol{\sigma}
+
\rho\mathbf{b}
=
\diver\left(
\boldsymbol{\sigma}^{\mathrm{hyp}}
+
\boldsymbol{\sigma}^{\mathrm{act}}
\right)
+
\rho\mathbf b^{\mathrm{pass}}
=
\diver\boldsymbol{\sigma}^{\mathrm{hyp}}
+
\rho\left(
\mathbf b^{\mathrm{pass}}
+
\mathbf b^{\mathrm{act}}
\right)\,,
\end {aligned}
\end{equation}
where we 
define the effective active body force 
$\rho \mathbf b^{\mathrm{act}}
:=
\operatorname{div}\boldsymbol{\sigma}^{\mathrm{act}},
$ 
by
\begin {align}
{
\rho\mathbf{b}^{\mathrm{act}}
=
A\mathbf{R}\operatorname{grad}(\operatorname{div}\mathbf{u})
+
K\mathbf{R}{\Delta}\mathbf{u}\,.
}
\end {align}
The Navier equation can then be written as
\begin {align}
{
\rho\ddot{\mathbf{u}}
=
\left(
\mu\mathbf{I}+K\mathbf{R}
\right){\Delta}\mathbf{u}
+
\left(
(\lambda + \mu)\mathbf{I}+A\mathbf{R}
\right)
\operatorname{grad}(\operatorname{div}\mathbf{u})
+
\rho\mathbf{b}^{\mathrm{pass}}\,.
}
\end {align}
Thus, both odd-elastic contributions admit a simple interpretation at
the level of the bulk equations. The $K$-term is the ordinary shear
force $\mu{\Delta}\mathbf{u}$ rotated clockwise through $\pi/2$ and scaled by $K/\mu$ (for $\mu\neq0$), whereas the
$A$-term is the ordinary force associated with gradients of dilation,
$(\lambda+\mu)\operatorname{grad}(\operatorname{div}\mathbf{u})$, similarly rotated clockwise and rescaled by $A/(\lambda+\mu)$ when $\lambda+\mu\neq0$. 

There is, however, a  subtle point.
Replacing $\boldsymbol{\sigma}^{\mathrm{act}}$ by
$\rho\mathbf{b}^{\mathrm{act}}$ is equivalent at the level of the
\emph{bulk} balance equation because only
$\sigma_{ij,j}^{\mathrm{act}}$ enters that equation. However, the usual relationship between stresses, tractions, and forces needs to be considered.  In the stress representation, the
active term contributes the surface traction
\begin {align}
\mathbf{t}^{\mathrm{act}}
=
\boldsymbol{\sigma}^{\mathrm{act}}\mathbf{n}\,,
\end {align}
whereas an active body force produces no corresponding surface
traction. Where did it go? The key is to realize that the physically relevant quantity is not the traction but the \textit{resultant force} acting on  a material subregion. For a material subregion $P$, the two representations give the same resultant force by the divergence theorem, although their local surface tractions differ:
\begin {align}
\int_P\rho\mathbf{b}^{\mathrm{act}}\,\text dv
=
\int_P\operatorname{div}\boldsymbol{\sigma}^{\mathrm{act}}\,\text dv
=
\int_{\partial P}\boldsymbol{\sigma}^{\mathrm{act}}\mathbf{n}\,\text da\,.
\end {align}
 We conclude that the two continuum representations are  completely equivalent as they give identical bulk linear-momentum equations and resultant forces. 

How about the elusive body torques? Whether activity is represented through deformation-dependent body forces or through an odd contribution to the stress, the general case $A\neq 0$ necessarily retains an active torque. Indeed, the $A$-term produces an antisymmetric contribution to the Cauchy stress, and therefore carries a nonzero local moment that must enter the balance of angular momentum. If the active contribution is transferred from the stress to an effective body force in the balance of linear momentum, this does not remove the associated torque; it merely makes it invisible in that particular equation. The active torque remains present in the angular-momentum balance and must be accounted for by the appropriate body-torque, couple-stress, or microstructural terms.  Note that matching a boundary-value problem also requires adjusted tractions and consistent power accounting. In the next section, we make this hidden torque explicit by deriving the general balance equations and showing how the $A$-dependent contribution necessarily reappears in the angular-momentum balance and must be properly balanced.

\section{A fully nonlinear theory}

There is an inherent danger in attempting to generalize a reduced theory such as linear elasticity directly, since the assumptions introduced in obtaining the reduced theory may hide the mechanisms that one wishes to introduce, a methodological point that was often emphasized by Truesdell in his discussions of nonlinear continuum mechanics
\cite{Truesdell1984}. For instance, in linear isotropic elasticity, shear and normal response decouple. That decoupling is a consequence of the linearized theory, not a general principle of elasticity \cite{Truesdell1966}. 

Accordingly, a systematic procedure to derive a particular theory is to begin with the exact nonlinear theory, extend its kinematics, balance laws, or constitutive structure to incorporate the physical process of interest, such as active forces or torques, and only then obtain the corresponding linear or quadratic theory by a consistent small-deformation expansion. This approach has the important advantage that the generalized exact theory and its linear reduction can be compared explicitly, making clear which properties survive linearization and which are lost in the process. 

In particular, the absence of a constitutive effect in the linear theory does not imply its absence from the underlying nonlinear theory. A striking example arises for three-dimensional isotropic materials: isotropy imposes sufficiently strong restrictions that the linear elastic response always has major symmetry and hence cannot exhibit odd elasticity, whereas a nonlinear isotropic Cauchy elastic material does not need to be hyperelastic and can possess nonconservative constitutive responses whose leading manifestations occur beyond linear order as we will show explicitly.

A useful pedagogical way to formulate a general \textit{exact} theory of continuum mechanics is to separate its construction into three stages \cite{Ogden1997}. The first is \textit{kinematics}, in which one specifies the admissible motions and deformations of a body and introduces the corresponding measures of \textit{strain}. The second is \textit{mechanics}, in which physical fields such as mass density and \textit{stress} are introduced together with their associated balance laws. The third is the specification of the \textit{constitutive laws}, which close the system by prescribing the material response between stress and strains. The first two stages are general and universal and apply, with the appropriate constitutive specialization, to fluids, gases, and solids \cite{gurtin1982introduction}. As such, we will only briefly recall the important concepts and quantities (for details, there are many excellent textbooks \cite{MarsdenHughes1983,Ogden1997,GurtinFriedAnand2010,TruesdellNoll2004NonlinearFieldTheories}). The distinction between Cauchy elasticity and active mechanical processes enters only at the constitutive level, through the particular form adopted for the stress response and for any additional active force or torque contributions.

\subsection{Kinematics}

Here we will follow the notation from \cite{goriely17}. Let $\mathcal{B}_0\subset\mathbb{R}^3$ be a reference configuration of a body and $\mathcal{B}_t$ its current configuration at time $t$. A material point is labeled by $\mathbf{X}\in\mathcal{B}_0$, and its current position is given by the motion
$\mathbf{x}=\boldsymbol{\chi}(\mathbf{X},t),
$ where 
$\boldsymbol{\chi}_t:\mathcal{B}_0\rightarrow\mathcal{B}_t$ is an orientation-preserving diffeomorphism. The deformation gradient and its Jacobian are
\begin{align}
\mathbf{F}=\Grad\mathbf{x},
\qquad
J=\det\mathbf{F}>0\,.
\label{eq:FJ}
\end{align}
Capitalized differential operators refer to the reference variables $\mathbf{X}$ and lower-case operators to the current variables $\mathbf{x}$. The material and spatial velocities are given as
\begin{align}
\mathbf{V}(\mathbf{X},t)=\dot{\mathbf{x}}(\mathbf{X},t)\,,
\qquad
\mathbf{v}(\mathbf{x},t)=\mathbf{V}(\boldsymbol{\chi}^{-1}_t(\mathbf{x}),t)\,,
\label{eq:velocity}
\end{align}
and the spatial representation of material acceleration is $\dot{\mathbf v}=\partial_t\mathbf v+(\mathbf v\cdot\grad)\mathbf v$. 
While the deformation gradient is the primary kinematic variable, the relevant one for mechanics is the right Cauchy--Green tensor  $\mathbf{C}=\mathbf{F}^{\mathsf{T}}\mathbf{F}$ that contains the stretch information independently of a superposed rigid rotation.

\subsection{Mechanics: forces and torques, stresses, and couple stresses}

Let $P_t\subset\mathcal B_t$ be an arbitrary spatial subregion convecting with the body.\footnote{We say that $P_t$ convects with the body $\mathcal B_t$ if there exists a material subregion $P_0\subset\mathcal B_0$, such that $P_t = \boldsymbol{\chi}(P_0,t)$ for all $t$.}
The current \textit{mass density} is $\rho(\mathbf x,t)$. The  body force per unit mass is $\mathbf b$, so that $\rho\mathbf b$ is the \textit{body-force density} per unit current volume. The \textit{traction} on an oriented surface with outward unit normal $\mathbf n$ is denoted $\mathbf t(\mathbf x;\mathbf n)$. Assuming Cauchy's traction postulate, the tetrahedron argument and the Cauchy's stress theorem prove the existence of a second-order stress tensor such that 
\begin{align}
\mathbf t(\mathbf x;\mathbf n)=\boldsymbol{\sigma}(\mathbf x)\mathbf n\,,
\label{eq:traction}
\end{align}
where $\boldsymbol{\sigma}$ is the \textit{Cauchy stress}. In particular, $\mathbf t(\mathbf x;-\mathbf n)=-\mathbf t(\mathbf x;\mathbf n)$, independently of whether $\boldsymbol{\sigma}$ is symmetric, as previously discussed.

Importantly for our discussion and less common in standard descriptions of elasticity, we also admit a  \textit{body torque} per unit mass $\mathbf c$, so that $\rho\mathbf c$ is a body-torque density, as well as a \textit{tractive couple} $\boldsymbol{\mu}(\mathbf x;\mathbf n)$. The corresponding Cauchy representation is
\begin{align}
\boldsymbol{\mu}(\mathbf x;\mathbf n)=\mathbf M(\mathbf x)\mathbf n\,,
\label{eq:coupletraction}
\end{align}
where $\mathbf M$ is the couple-stress tensor. Thus $\boldsymbol{\sigma}$ transmits force across an internal surface, $\rho\mathbf b$ acts through volume, $\mathbf M$ transmits moment across a surface, and $\rho\mathbf c$ acts as a volume torque. Assuming no exchanges of mass, the balance of mass is a conservation law of the form
\begin{align}
\frac{\dd}{\dd t}\int_{P_t}\rho\,\dd v=0\,.
\label{eq:massintegral}
\end{align}
Localization gives
\begin{align}
\dot\rho+\rho\,\diver\mathbf v=0\,.
\label{eq:masslocal}
\end{align}
The integral balance of linear momentum reads
\begin{align}
\frac{\dd}{\dd t}\int_{P_t}\rho\mathbf v\,\dd v
=
\int_{P_t}\rho\mathbf b\,\dd v
+
\int_{\partial P_t}\boldsymbol{\sigma}\mathbf n\,\dd a\,.
\label{eq:linmomintegral}
\end{align}
Using mass conservation, localization yields the first Cauchy equation\footnote{There are two possible definitions for the divergence of a second-order tensor. Here we take it on its second index \cite{GurtinFriedAnand2010}, so that 
$(\diver\mathbf A)_i=A_{ij,j},$ which implies that $
\int_{\partial P}\mathbf A\mathbf n\,\dd a
=
\int_P\diver\mathbf A\,\dd v.$}
\begin{align}
\rho\dot{\mathbf v}
=
\diver\boldsymbol{\sigma}+\rho\mathbf b\,.
\label{eq:linmomlocal}
\end{align}
Let us choose an arbitrary fixed point $\mathbf x_0$. In the absence of  independent microrotation, the balance of angular momentum is written as
\begin{equation}
\begin{aligned}
\frac{\dd}{\dd t}
\int_{P_t}(\mathbf x-\mathbf x_0)\times\rho\mathbf v\,\dd v
=
\int_{P_t}
\left[(\mathbf x-\mathbf x_0)\times\rho\mathbf b+\rho\mathbf c\right]\dd v
+
\int_{\partial P_t}
\left[(\mathbf x-\mathbf x_0)\times\boldsymbol{\sigma}\mathbf n
+\mathbf M\mathbf n\right]\dd a\,.
\label{eq:angmomintegral}
\end{aligned}
\end{equation}
Let $\boldsymbol{\sigma}_{\times}$ denote the axial invariant of $\boldsymbol{\sigma}$, defined by $(\boldsymbol{\sigma}_{\times})_i := \epsilon_{ijk}\sigma_{jk}$.\footnote{This is related to the axial vector associated with $\operatorname{skw}\boldsymbol{\sigma}$, via $\operatorname{ax}(\operatorname{skw}\boldsymbol{\sigma}) := -1/2 \, \boldsymbol{\sigma}_{\times}$.}
Then
\begin{align}
\int_{\partial P_t}
(\mathbf x-\mathbf x_0)\times\boldsymbol{\sigma}\mathbf n\,\dd a
=
\int_{P_t}
\left[(\mathbf x-\mathbf x_0)\times\diver\boldsymbol{\sigma}
-\boldsymbol{\sigma}_{\times}\right]\dd v\,,
\label{eq:momentidentity}
\end{align}
and
\begin{align}
\int_{\partial P_t}\mathbf M\mathbf n\,\dd a
=
\int_{P_t}\diver\mathbf M\,\dd v\,.
\label{eq:couplediv}
\end{align}
Substitution of~\eqref{eq:linmomlocal} into~\eqref{eq:angmomintegral} and localization then gives the second Cauchy equation expressing the local balance of angular momentum
\begin{align}
\rho\mathbf c+\diver\mathbf M-\boldsymbol{\sigma}_{\times}=\mathbf0\,.
\label{eq:angmomlocal}
\end{align}
 In the absence of independent spin inertia,
 \eqref{eq:angmomlocal} implies
 $\boldsymbol{\sigma}=\boldsymbol{\sigma}^{\mathsf T}$ if and only if
 $\rho\mathbf c+\diver\mathbf M=\mathbf0$. The non-polar choice $\mathbf
 c=\mathbf0$ and $\mathbf M=\mathbf0$ is sufficient.

\subsection{Constitutive theory: Cauchy elasticity}

The mechanical balances do not determine the material response. 
For a simple elastic material without memory, the stress at a material point depends only on the present deformation gradient at that point, and not on its past, on spatial gradients of the deformation gradient, or on the deformation of neighboring material points.
Thus, a general, possibly inhomogeneous, \textit{simple Cauchy elastic} material with a chosen natural configuration is described with respect to a stress-free configuration by
\begin{align}
\boldsymbol{\sigma}=\widehat{\boldsymbol{\sigma}}(\mathbf F),\qquad
\widehat{\boldsymbol{\sigma}}(\mathbf I)=\mathbf 0\,.
\label{eq:cauchygeneral}
\end{align}
A possible dependence on $\mathbf{X}$ is understood but omitted for notational simplicity. A fundamental restriction on the constitutive law is {objectivity}, which is distinct from Galilean invariance. \textit{Objectivity} (equivalently, the \textit{Principle of Material Frame-Indifference}) is the requirement that the physical laws and constitutive response of a material be independent of the observer used to describe them. More precisely, if two observers are related by a time-dependent rigid change of spatial frame, $\mathbf{x}^{*}=\mathbf{Q}(t)\mathbf{x}+\mathbf{c}(t)$ with $\mathbf{Q}(t)\in\mathrm{SO}(3)$, then the Cauchy stress and deformation gradient transform as $\boldsymbol{\sigma}^{*}=\mathbf Q\boldsymbol{\sigma}\mathbf Q^{\mathsf{T}}$ and $\mathbf F^{*}=\mathbf Q\mathbf F$. Hence, the constitutive law \eqref{eq:cauchygeneral} must satisfy the following condition
\begin{align}
\widehat{\boldsymbol{\sigma}}(\mathbf Q\mathbf F)
=
\mathbf Q\,\widehat{\boldsymbol{\sigma}}(\mathbf F)\,\mathbf Q^{\mathsf{T}}\,,\qquad \forall\,\mathbf{Q}(t)\in\mathrm{SO}(3)\,.
\label{eq:objectivity-cauchy-law}
\end{align} 
In continuum mechanics, \textit{objectivity} and \textit{invariance under superposed rigid motions} (sometimes termed ``deformation dependence'') are generally used synonymously, although historically and in some axiomatic treatments distinctions in terminology can be made \cite{Murdoch1982,Murdoch2001,Murdoch2003}. Importantly, objectivity is not a material symmetry: physically rotating a material relative to an inertial frame, substrate, field, or other external structure can change its response without violating objectivity, because objectivity concerns a change of observer in which \textit{all} physical quantities and external structures are transformed consistently, rather than a physical rotation of the material relative to its environment.

For an objective Cauchy elastic material, we use the right Cauchy--Green tensor $\mathbf C=\mathbf F^{\mathsf{T}}\mathbf F$ and introduce the first and second Piola--Kirchhoff stresses:
\begin{align}
&\mathbf P=
J\boldsymbol{\sigma}\mathbf F^{-\mathsf{T}},\qquad 
\mathbf S=\mathbf F^{-1}\mathbf P
=
J\mathbf F^{-1}\boldsymbol{\sigma}\mathbf F^{-\mathsf{T}}\,.
\label{eq:S-from-sigma-general}
\end{align}
We now restrict the potential formulation to symmetric force stress, as obtained when body torque and couple stress both vanish. Objectivity then gives $\mathbf S=\widehat{\mathbf S}(\mathbf C)$, and the stress power per unit reference volume is
$\mathbf P:\dot{\mathbf F}=J\boldsymbol\sigma:\grad\mathbf v=(1/2)\mathbf S:\dot{\mathbf C}$.
For asymmetric stress, $(1/2)\mathbf S:\dot{\mathbf C}$ omits rotational force-stress power, so the following strain-space potential representation does not describe that sector by itself. 
In \textit{hyperelasticity}, there exists a strain-energy density $\psi(\mathbf C)$ from which the second Piola--Kirchhoff stress tensor derives according to the Doyle--Ericksen formula \citep{DoyleEricksen1956,MarsdenHughes1983}:
\begin{align}
\mathbf S=2\frac{\partial \psi}{\partial\mathbf C}.
\label{eq:hyperelastic}
\end{align}
Importantly, a general Cauchy elastic material need not admit such a single potential. However, there is still a general formulation in terms of multiple potentials first proposed by Edelen \citep{Edelen1977,YavariGoriely2025}. The key to this formulation is to encode the \textit{stress-work one-form} $\boldsymbol{\Omega}$, now the central object of the theory, on the six-dimensional manifold of symmetric positive-definite tensors $\mathbf C$. On regular regions where the Pfaffian class is constant, Darboux's theorem gives a local representation of $\boldsymbol{\Omega}$ using at most six scalar potentials:
\begin{align}
\boldsymbol{\Omega} =\phi_1\dd\psi_1+\phi_2\dd\psi_2+\phi_3\dd\psi_3\,,
\label{eq:edelenforms}
\end{align}
where $\phi_\alpha=\phi_\alpha(\mathbf C)$ and $\psi_\alpha=\psi_\alpha(\mathbf C)$. The corresponding generalized Doyle--Ericksen relation is then
\begin{align}
\mathbf S
=
2\sum_{\alpha=1}^{3}
\phi_\alpha(\mathbf C)
\frac{\partial\psi_\alpha(\mathbf C)}{\partial\mathbf C}\,.
\label{eq:edelenDE}
\end{align}
 A \textit{type-$N$ Edelen material} contains $N$ potentials. It contains simpler type-$(N\!\!-\!\!k)$ Edelen materials as particular cases (with $k$ from 1 to $N-1$).  For instance, hyperelasticity  is a type-I Edelen material and corresponds to the specialization of the exact form $\boldsymbol{\Omega}=\dd \psi$ (obtained for instance by setting $\phi_1=1,\psi_1=\psi$ and all others to 0). To underline the necessity to introduce new potentials, we refer to  materials that require exactly $N$ potentials as  \textit{true type-$N$ Edelen material}. For instance, Ericksen materials of the form $\boldsymbol{\Omega} =\phi_1\dd\psi_1$ that are not hyperelastic are true type-2 Edelen materials.

\subsection{Brief history}\label{sec:history}

As the name suggests, the constitutive distinction between Cauchy elasticity and hyperelasticity predates the modern terminology of odd elasticity by about 200 years. Indeed, after introducing the fundamental principle of continuum mechanics, Cauchy turned his attention to the constitutive laws of elasticity. In his memoir in the volume dated 1829, he proposed a general linear relation between stresses and strains for anisotropic materials with 36 independent elastic moduli in equations (7)--(8) of \cite{Cauchy1829MassesContinues}. 
However, when discussing the derivation of these equations, Cauchy gives credit to Poisson stating \textit{“We shall follow a method similar to the one M. Poisson used to establish formulas (7) and (8).”}  \cite{Poisson1829Equilibre}. 

  The energy-based theory, leading to major symmetries, is a later and more restrictive development. In his memoir on the reflection and refraction of light, read in 1837 and separately published in 1838, Green introduced a potential principle for internal forces; his related supplement and paper on propagation in crystallized media develop this approach, including a reduction from 36 to 21 moduli of the general quadratic potential~\cite{Green1839ReflectionRefraction,Green1839Supplement,Green1839CrystallizedMedia}.

In the rapid post-WWII development of continuum mechanics, it was Truesdell, a great historian of sciences and theory builder, who coined the term \textit{Cauchy elasticity} in 1952 to denote the general theory of elasticity in which stresses are functions of the deformation gradient in contrast to \textit{Green elasticity} (now usually referred to as \textit{hyperelasticity}) for the restriction to those materials for which the stresses can be derived from a potential~\cite{Truesdell1952MechanicalFoundations,TruesdellNoll2004NonlinearFieldTheories}. 

Cauchy elasticity has not received much attention in continuum mechanics due to the fact that passive materials, the main system of study in the last century, are typically represented by hyperelastic materials. Hence, energy-based models came to dominate nonlinear solid mechanics. Yet it was retained in the rational-mechanics literature and developed through the work of Ericksen, Edelen, and others  \citep{Ericksen1956,Edelen1977} who found no thermodynamic objection to the existence of such materials. Moreover, the possibility of nonzero work over a closed deformation cycle was well understood and amply discussed as illustrated  by Carroll~\citep{Carroll2009}. A modern and detailed covariant formulation and further historical account are given by Yavari and Goriely who also established the connection with the geometric Berry phase~\citep{YavariGoriely2025}.

\subsection{Asymmetric Cauchy stress with zero couple stress}
\label{sec:active-torque}

The constitutive structure given by \eqref{eq:edelenDE} concerns the ordinary Cauchy-elastic force-stress response. Once independent body torques are included, the total stress need not be symmetric. It is then useful to separate the stress into a symmetric Cauchy-elastic part and a part associated with active rotational mechanics. The latter is constrained jointly by constitutive assumptions and by the angular-momentum balance~\eqref{eq:angmomlocal}. In particular, we can look for a solution with no couple-stress by setting
\begin{equation}
\mathbf M=\mathbf 0\,.
\label{eq:Mzero}
\end{equation}
Then the angular-momentum balance reduces to
\begin{equation}
\boldsymbol{\sigma}_{\times}
=\rho\mathbf c
\,.
\label{eq:AM_M0}
\end{equation}
Thus, we reach an important conclusion: under the assumptions $\mathbf M=\mathbf0$ and no independent spin inertia, any antisymmetric Cauchy stress requires a corresponding body-torque density, despite the fact that  this torque does not appear explicitly in the linear-momentum equation. It is also important to note that the body torque is distinct from the torques induced by body forces (which does not generate antisymmetric stresses).

\subsection{Active stress versus active body force}
\label{sec:activeStress-activeBody}

Following the previous discussion and \cite{goriely2017five}, we can decompose the Cauchy stress as
\begin{align}
\boldsymbol{\sigma}
=
\boldsymbol{\sigma}^{\mathrm{elast}}
+
\boldsymbol{\sigma}^{\mathrm{act}}\,,
\label{eq:stressdecomp}
\end{align}
where $\boldsymbol{\sigma}^{\mathrm{elast}}$ is the ordinary symmetric Cauchy-elastic contribution, which may itself be non-hyperelastic, and $\boldsymbol{\sigma}^{\mathrm{act}}$ is an additional active stress. This decomposition is not unique. In Section~\ref{sec:odd-body-force}, the active part included both $A$ and $K$, whereas here it is convenient to include the symmetric $K$ response in $\boldsymbol{\sigma}^{\mathrm{elast}}$. 
With zero couple stress and no independent spin inertia, the momentum equations are
\begin{align}
&\rho\dot{\mathbf v}
=
\diver\boldsymbol{\sigma}^{\mathrm{elast}}
+
\diver\boldsymbol{\sigma}^{\mathrm{act}}+\rho\mathbf b^{\mathrm{pass}}
\label{eq:LMactiveStress}\\
&\boldsymbol{\sigma}^{\mathrm{act}}_{\times}
=\rho\mathbf c^{\mathrm{act}}
\,,
\label{eq:AMactiveStress}
\end{align}
where we have assumed $\mathbf M=\mathbf0$ and used the fact that $\boldsymbol{\sigma}^{\mathrm{elast}}_{\times}
=0$
.  In this representation (the \textit{odd-stress representation}), we note from \eqref{eq:AMactiveStress} that an \textit{antisymmetric} active stress contribution must be balanced by a corresponding active torque density, $\rho\mathbf c^{\mathrm{act}}$, that arises in the angular momentum balance, but does not explicitly appear in the bulk equations.  This is exactly analogous to the general case of an asymmetric Cauchy stress discussed in Section~\ref{sec:active-torque}.

Alternatively, we could represent activity in the material by introducing an \textit{active force density}, $\rho\mathbf b^{\mathrm{act}}$ (the \textit{body-force representation}).  Again, denoting by $\boldsymbol{\sigma}^{\mathrm{elast}}$ the ordinary \textit{symmetric} Cauchy-elastic contribution, in this representation the linear and angular momentum equations are written as
\begin{align}
&\rho\dot{\mathbf v}
=
\diver\boldsymbol{\sigma}^{\mathrm{elast}}+\rho(\mathbf b^{\mathrm{pass}}+\mathbf b^{\mathrm{act}})
\label{eq:LMactiveBody}\\
&\boldsymbol{\sigma}^{\mathrm{elast}}_{\times}
=
\boldsymbol{0}
\,.
\label{eq:AMactiveBody}
\end{align}

On the surface, it might appear that the representations \eqref{eq:LMactiveStress}-\eqref{eq:AMactiveStress} and \eqref{eq:LMactiveBody}-\eqref{eq:AMactiveBody} cannot contain the same rotational information due to the appearance of an active torque density in \eqref{eq:AMactiveStress} but not in \eqref{eq:AMactiveBody}.  However, we recall that it is the cumulative active rotational effect described by the \textit{total active moment} acting on a subregion $P_t\subset\mathcal B_t$, $\mathcal M^{\mathrm{act}}(P_t)$, that is the physically relevant quantity.  By identifying the active stress and force contributions in \eqref{eq:LMactiveStress} and \eqref{eq:LMactiveBody}, respectively,
\begin{align}
\diver\boldsymbol{\sigma}^{\mathrm{act}}
=
\rho\mathbf b^{\mathrm{act}} \,,
\label{eq:bactdef}
\end{align}
and noting that the moment of the active surface traction about the point $\mathbf x_0 \in \mathcal B_t$ is
\begin{align}
\int_{\partial P_t}
\mathbf r\times
\boldsymbol{\sigma}^{\mathrm{act}}\mathbf n\,\dd a
=
\int_{P_t}
\left[
\mathbf r\times\diver\boldsymbol{\sigma}^{\mathrm{act}}
-
\boldsymbol{\sigma}^{\mathrm{act}}_{\times}
\right]\dd v\,,
\label{eq:activeStressMoment}
\end{align}
where $\mathbf r=\mathbf x-\mathbf x_0$, we find the total active moment to be
\begin{align}
\mathcal M^{\mathrm{act}}(P_t)
&=
\underbrace{
\int_{\partial P_t}
\mathbf r\times
\boldsymbol{\sigma}^{\mathrm{act}}\mathbf n\,\dd a
+
\int_{P_t}\rho\mathbf c^{\mathrm{act}}\,\dd v}_{\text{Odd-Stress Repr.}}
=
\int_{P_t}
\mathbf r\times
\diver\boldsymbol{\sigma}^{\mathrm{act}}\,\dd v
=
\underbrace{
\int_{P_t}
\mathbf r\times\rho\mathbf b^{\mathrm{act}}\,\dd v}_{\text{Body-Force Repr.}}
\,.
\label{eq:momentEquivalence}
\end{align}
This equation is particularly pertinent for our discussion.  The active torque explicitly appearing in the odd-stress representation is not made physically irrelevant by moving to the naturally identified body-force representation.  In the body-force representation the same rotational action is carried by the spatial moment of the effective active force distribution, and thus, the rotational content is hidden from the bulk equations.

\subsection{Linearization and recovery of odd elasticity}
\label{sec:linearisation}

We now linearize about a stress-free reference configuration by writing $\mathbf x=\mathbf X+\mathbf u$ to obtain
\begin{equation}
\begin{aligned}
\mathbf F=\mathbf I+\Grad\mathbf u\,,\qquad
\mathbf C=\mathbf I+2\boldsymbol\varepsilon
+O(\lVert\Grad\mathbf u\rVert^2)\,,\qquad
\boldsymbol\varepsilon=\sym(\Grad\mathbf u)\,.
\label{eq:linearKinematics}
\end{aligned}
\end{equation}
For a smooth Cauchy-elastic constitutive law with zero residual stress, Taylor expansion gives, to first order,
\begin{align}
\sigma_{ij}^{\mathrm{elast}}
=\mathbb C^{\mathrm{elast}}_{ijkl}\,\varepsilon_{kl}\,,
\qquad
\mathbb C^{\mathrm{elast}}_{ijkl}=\mathbb C^{\mathrm{elast}}_{jikl}=\mathbb C^{\mathrm{elast}}_{ijlk}\,.
\label{eq:linearCauchy}
\end{align}
The right minor symmetry follows from the symmetry of $\boldsymbol\varepsilon$ and the left minor symmetry from the symmetry of the ordinary Cauchy-elastic stress. No major symmetry  is required unless further potential or reciprocity assumptions are imposed. This is the general linear Cauchy elasticity theory with 36 coefficients. 

In two dimensions, the Cauchy stress includes the $K$ term and requires no active body torque. The $A$ term belongs to the asymmetric active stress and requires torque balance. Its contribution to the bulk linear-momentum equation can be represented by the active body-force density (using the notation of Section~\ref{sec:odd-body-force})
\begin{equation}
\rho b^{\mathrm{act}}_i
=
A \epsilon_{ij}u_{k,kj}\,,
\qquad
\rho\mathbf b^{\mathrm{act}}
=
A\mathbf{R}\operatorname{grad}(\operatorname{div}\mathbf{u})\,.
\end{equation}
In the stress representation, when couple stress and independent spin inertia vanish,
the same $A$ term  gives
\begin{equation}
\rho c^{\mathrm{act}}_3=\sigma^A_{12}-\sigma^A_{21}=2A\operatorname{div}\mathbf u\,.
\label{eq:planar-A-body-torque}
\end{equation}

\section{Three-dimensional Cauchy elasticity}
\label{sec:three-dimensional-cauchy}

\subsection{Isotropic materials}
\label{subsec:three-dimensional-isotropy}

We consider a homogeneous, compressible, objective Cauchy elastic material with no body torque and no couple stress. The balance of angular momentum then requires the Cauchy stress to be symmetric. As discussed, objectivity implies that the constitutive law may be expressed  as
$\mathbf S=\widehat{\mathbf S}(\mathbf C)$. Isotropy is a material symmetry that implies that
\begin{align}
\widehat{\mathbf S}(\mathbf Q^{\mathsf{T}}\mathbf C\mathbf Q)
=
\mathbf Q^{\mathsf{T}}\,\widehat{\mathbf S}(\mathbf C)\,\mathbf Q\,,
\qquad
\forall\,\mathbf Q\in \mathrm{O}(3)\,.
\label{eq:3d-material-isotropy}
\end{align}
The classical representation theorem therefore gives us~\citep{YavariGoriely2025}
\begin{align}
\mathbf S
&=
\beta_0\mathbf I+\beta_1\mathbf C+\beta_{-1}\mathbf C^{-1}\,,
\label{eq:3d-isotropic-S}
\end{align}
where the scalar response functions $\beta_\alpha$ depend on the principal invariants
\begin{align}
I_1=\tr\mathbf C,
\qquad
I_2=\frac12\left[(\tr\mathbf C)^2-\tr(\mathbf C^2)\right]\,,
\qquad
I_3=\det\mathbf C=J^2\,.
\label{eq:3d-invariants}
\end{align}
For a stress-free reference configuration, $\mathbf C=\mathbf I$ and hence
\begin{align}
\beta_{-1}(3,3,1)+\beta_0(3,3,1)+\beta_1(3,3,1)=0\,.
\label{eq:3d-stress-free-isotropic}
\end{align}
The corresponding Cauchy stress is written as
\begin{align}
\boldsymbol{\sigma}
=
J^{-1}
\left(
\beta_{-1}\mathbf I+
\beta_0\mathbf B+
\beta_1\mathbf B^2
\right)\,,
\qquad
\mathbf B=\mathbf F\mathbf F^{\mathsf{T}}\,.
\label{eq:3d-isotropic-sigma}
\end{align}
Every tensor in \eqref{eq:3d-isotropic-S} is a function of the symmetric tensor $\mathbf C$, and hence $\mathbf S$ is symmetric. Equivalently, \eqref{eq:3d-isotropic-sigma} is symmetric. Thus objectivity and isotropy are fully compatible with the balance of angular momentum and do not, by themselves, imply hyperelasticity.

The local stress work per unit reference volume defines the one-form
\begin{align}
\boldsymbol{\Omega}
=
\frac12\mathbf S:\dd\mathbf C\,.
\label{eq:3d-work-one-form-C}
\end{align}
On the simply connected manifold of positive-definite symmetric tensors, a strain-energy density exists if and only if this one-form is closed, or equivalently exact:
\begin{align}
\dd\boldsymbol{\Omega}=0
\quad\Longleftrightarrow\quad
\frac{\partial S_{AB}}{\partial C_{CD}}
=
\frac{\partial S_{CD}}{\partial C_{AB}}\,.
\label{eq:3d-hyperelastic-integrability}
\end{align}
On regular regions of invariant space for a compressible isotropic Cauchy material, Darboux's theorem reduces the possible local forms of the work one-form to~\citep{YavariGoriely2025}
\begin{align}
\boldsymbol{\Omega}=\dd\psi\,,
\qquad
\boldsymbol{\Omega}=\phi\,\dd\psi\,,
\qquad
\boldsymbol{\Omega}=\phi\,\dd\psi+\dd\chi\,.
\label{eq:3d-isotropic-darboux}
\end{align}
The first case corresponds to a hyperelastic material (type-I Edelen). The second is a type-II Edelen or \textit{Ericksen material} \citep{YavariGoriely2025}, while the third is the most general local form for a compressible isotropic Cauchy elastic material (type-III Edelen material).

\subsubsection{An example of an Ericksen material}

To construct a simple example of an Ericksen material, we consider the following generalization of a compressible isotropic neo-Hookean material:
\begin{equation}
    \label{eq:ericksen}
    \phi = \left(\frac{I_2}{3}\right)^m \,, 
    \qquad 
    \psi 
    = \frac{\mu}{2} (I_1-3) 
    - \mu \log\left( J \right) 
    + \frac{\lambda}{2} \left[\log\left( J\right)\right]^2 \,,
\end{equation}
where $\mu$ and $\lambda$ are material moduli and $m$ is a dimensionless parameter, and $I_1$, $I_2$ and $I_3$ are the principal isotropic invariants of $\mathbf C$, defined by
\begin{equation}
    I_1 = \tr \mathbf C \,, \quad
    I_2 = \frac{1}{2} \left[ \left( \tr \mathbf C\right)^2 - \tr\left( \mathbf C^{2} \right)\right] \,, \quad
    I_3 = \det \mathbf C = J^2 \,.
\end{equation}
Computing $\dd \boldsymbol \Omega_E=\dd \phi \wedge \dd \psi $, we find
\begin{equation}
    \dd \boldsymbol \Omega_E 
    = 
    \frac{m}{6}\left(\frac{I_2}{3}\right)^{m-1}
    \left\{
    \mu \dd I_2 \wedge \dd I_1
    +
    \left(
        \frac{\lambda \log\left( J\right) - \mu}{J^2}
    \right)
    \dd I_2 \wedge \dd I_3
    \right\}
\end{equation}
which is not identically zero for $m\neq0$ and a nontrivial generating potential (in particular, for $\mu>0$). Therefore, such a material is not hyperelastic.  The exceptional case is $m=0$, in which $\dd \boldsymbol \Omega_E=0$ and the material reverts to being neo-Hookean.  Because $I_2=3$ in the reference state, the normalization gives $\phi=1$ there. Thus $m$ controls the nonlinear departure from hyperelasticity while the infinitesimal Lam\'e moduli are $\lambda$ and $\mu$, as shown below.

We compute the work around a the counterclockwise rectangular cycle with principal Green-strain side lengths $A,B>0$ and $\lambda_3=1$. Set $\lambda_A=\sqrt{1+2A}$ and $\lambda_B=\sqrt{1+2B}$. The vertices in the $(\lambda_1,\lambda_2)$-plane are $(1,1)$, $(\lambda_A,1)$, $(\lambda_A,\lambda_B)$, and $(1,\lambda_B)$. The rectangular cycle in principal-stretch space in a counterclockwise orientation maps to a curvilinear boundary in principal-invariant space passing through the points 
\begin{align}
    (I_1,I_2,I_3) = 
    (3,3,1), \, 
    (\lambda_A^2+2,2\lambda_A^2+1,\lambda_A^2), \, 
    (\lambda_A^2+\lambda_B^2+1,\lambda_A^2+\lambda_B^2+\lambda_A^2\lambda_B^2,\lambda_A^2\lambda_B^2), \, 
    (\lambda_B^2+2,2\lambda_B^2+1,\lambda_B^2) \,.
\end{align}
Denoting by $\Sigma$ an appropriate oriented surface with boundary $\Gamma$, an application of Stokes' theorem gives
\begin{align}
    W^{\text{Erick}}_{\Gamma} 
    &=
    \oint_{\Gamma}\boldsymbol{\Omega}_{E}
    =
    \int_{\Sigma}\dd \boldsymbol \Omega_E
    =
    -\frac{\mu}{6}\int_{\Sigma}
    \left(\dd I_1\wedge\dd I_2+I_3^{-1}\dd I_2\wedge\dd I_3\right)\\
    &=\frac{\mu}{3}\left[
    \frac{(\lambda_A^2-1)(\lambda_B^2-1)(\lambda_B^2-\lambda_A^2)}{4}
    +(\lambda_B^2-1)\log \lambda_A-(\lambda_A^2-1)\log \lambda_B\right]\\
    &=\frac{4\mu}{3}AB(B-A)+O(\epsilon^4)\,,
\end{align}
where $\epsilon=\max\{A,B\}$. 
\subsubsection{Carroll's isotropic non-hyperelastic material}
Carroll~\citep{Carroll2009} gives a particularly transparent example. The polar decomposition theorem states that we can write $\mathbf F=\mathbf Q\mathbf U$, where $\mathbf Q\in\mathrm{SO}(3)$ and $\mathbf U=\mathbf C^{\frac{1}{2}}$. Then a Cauchy material is obtained by prescribing the first Piola--Kirchhoff stress as
\begin{align}
&\mathbf P
=
\mathbf Q\,\boldsymbol{\Psi}(\mathbf U)\,,
\qquad
\boldsymbol{\Psi}(\mathbf U)
=
2\mu\log\mathbf U
+\lambda\,\tr(\log\mathbf U)\mathbf I\,,
\qquad
\mu>0\,,
\quad
\lambda>0\,.
\label{eq:carroll-exact-law}
\end{align}
Since $\log\mathbf I=\mathbf0$, the reference configuration is stress free. This constitutive law is both objective and isotropic.
It follows that
\begin{align}
\boldsymbol{\sigma}
=
J^{-1}\mathbf P\mathbf F^{\mathsf{T}}
=
J^{-1}\mathbf Q\boldsymbol{\Psi}(\mathbf U)\mathbf U\mathbf Q^{\mathsf{T}}\,,
\label{eq:carroll-cauchy-stress}
\end{align}
is symmetric.  Let $\lambda_i$ be the \textit{principal stretches} (the eigenvalues of $\mathbf U$). The principal first Piola--Kirchhoff stresses associated with \eqref{eq:carroll-exact-law} are
\begin{align}
p_i
=
2\mu\log\lambda_i
+\lambda\log J,
\qquad
J=\lambda_1\lambda_2\lambda_3\,.
\label{eq:carroll-principal-force}
\end{align}
A hyperelastic potential $W(\lambda_1,\lambda_2,\lambda_3)$ would require $p_i=\partial W/\partial\lambda_i$ and hence equality of mixed derivatives. For $i\neq j$,
\begin{align}
\frac{\partial p_i}{\partial\lambda_j}
=
\frac{\lambda}{\lambda_j},
\qquad
\frac{\partial p_j}{\partial\lambda_i}
=
\frac{\lambda}{\lambda_i}\,.
\label{eq:carroll-failure-integrability}
\end{align}
These expressions are unequal for generic deformations, proving that the material is not hyperelastic.
The  Darboux--Edelen representation on principal-stretch space is
\begin{equation}
\boldsymbol{\Omega}_{\lambda}=\sum_{i=1}^{3}p_i\,\dd\lambda_i=\dd\chi+\phi\,\dd\psi,
\label{eq:carroll-edelen-form}
\end{equation}
where
\begin{equation}
\chi=2\mu\sum_{i=1}^{3}\left(\lambda_i\log\lambda_i-\lambda_i+1\right)\,,\qquad\phi=\lambda\log J\,,\qquad\psi=\lambda_1+\lambda_2+\lambda_3=\tr\mathbf U\,.
\label{eq:carroll-edelen-potentials}
\end{equation}
This form is generically not reducible to an Ericksen material. Indeed,
\begin{align}
\boldsymbol{\Omega}_{\lambda}\wedge\dd\boldsymbol{\Omega}_{\lambda}
&=
\dd\chi\wedge\dd\phi\wedge\dd\psi
\notag\\
&=
2\mu\lambda
\det
\begin{bmatrix}
\log\lambda_1&\log\lambda_2&\log\lambda_3\\
\lambda_1^{-1}&\lambda_2^{-1}&\lambda_3^{-1}\\
1&1&1
\end{bmatrix}
\dd\lambda_1\wedge\dd\lambda_2\wedge\dd\lambda_3\,,
\label{eq:carroll-not-ericksen}
\end{align}
which is not identically zero.
On every open set on which $\boldsymbol{\Omega}_{\lambda}$ is nonzero, the Frobenius criterion requires $\boldsymbol{\Omega}_{\lambda}\wedge\dd\boldsymbol{\Omega}_{\lambda}=0$ for a representation of the form $\widetilde\phi\,\dd\widetilde\psi$. Therefore, Carroll's constitutive equation is generically a true type-III Edelen material.

For the same rectangular cycle with principal Green-strain side lengths $A,B>0$, and hence stretch endpoints $\lambda_A,\lambda_B$, a direct computation shows that
\begin{align}
W_{\Gamma}
=
\oint_{\Gamma}\boldsymbol{\Omega}_{\lambda}
=
\lambda
\left[
(\lambda_B-1)\log\lambda_A-(\lambda_A-1)\log\lambda_B
\right]\,.
\label{eq:carroll-exact-cycle}
\end{align}

\subsection{Second-order Cauchy elasticity}
\label{subsec:second-order-odd}

We now expand to second  order to determine the first obstruction to hyperelasticity. 
Let $0<\epsilon\ll1$,  and consider a smooth family of deformations about the natural configuration
\begin{equation}
\begin{aligned}
\mathbf F_{\epsilon}
=
\mathbf I+\epsilon\mathbf H+O(\epsilon^2)\,,\qquad
\mathbf E_{\epsilon}
:=
\frac12(\mathbf F_{\epsilon}^{\mathsf{T}}\mathbf F_{\epsilon}-\mathbf I)
=
\epsilon\,\sym\mathbf H+O(\epsilon^2)\,,
\label{eq:small-parameter-green-strain}
\end{aligned}
\end{equation}
where $\mathbf H=\Grad\mathbf u_1$ for the leading displacement $\mathbf x_\epsilon=\mathbf X+\epsilon\mathbf u_1+O(\epsilon^2)$. 
We henceforth suppress the subscript $\epsilon$ and write $\mathbf E=O(\epsilon)$. 
We introduce the isotropic scalar invariants
\begin{align}
q_1=\tr\mathbf E\,,
\qquad
q_2=\tr(\mathbf E^2)\,,
\qquad
q_3=\tr(\mathbf E^3)\,.
\label{eq:E-invariants}
\end{align}
The change from the invariants $I_1,I_2,I_3$ of $\mathbf C$ in~\eqref{eq:3d-invariants} to $q_1,q_2,q_3$ follows from $\mathbf C=\mathbf I+2\mathbf E$. Explicitly,
\begin{equation}
\begin{aligned}
&I_1=3+2q_1,\quad I_2=3+4q_1+2q_1^2-2q_2,\\
&I_3=1+2q_1+2q_1^2-2q_2+\tfrac43q_1^3-4q_1q_2+\tfrac83q_3.
\end{aligned}
\label{eq:C-to-E-invariants}
\end{equation}
Conversely, Newton's identities give
\begin{equation}
\begin{aligned}
&q_1=\tfrac12(I_1-3),\quad q_2=\tfrac14\left(I_1^2-2I_2-2I_1+3\right),\\
&q_3=\tfrac18\left(I_1^3-3I_1I_2+3I_3-3I_1^2+6I_2+3I_1-3\right).
\end{aligned}
\label{eq:E-to-C-invariants}
\end{equation}
These identities are exact in three dimensions and imply
\begin{equation}
\log J=\tfrac12\log I_3=q_1-q_2+\tfrac43q_3+O(\epsilon^4),
\label{eq:logJ-in-E-invariants}
\end{equation}
which will be used to re-express the generating potentials in the small-strain invariants.

In our expansions below, remainders in one-forms refer to coefficient functions in Cartesian components of $\dd\mathbf E$; under an amplitude-scaled loop, $O(\epsilon^3):\dd\mathbf E$ contributes $O(\epsilon^4)$ work.
Since $\dd\mathbf C=2\dd\mathbf E$, the work one-form \eqref{eq:3d-work-one-form-C} becomes
\begin{align}
\boldsymbol{\Omega}=\mathbf S\!:\!\dd\mathbf E,
\label{eq:work-one-form-E}
\end{align}
and we use the work-conjugate pair $(\mathbf S,\mathbf E)$ throughout.  By the isotropic representation theorem and the Cayley--Hamilton identity, a symmetric isotropic tensor function of $\mathbf E$ can always be written locally as
\begin{align}
\mathbf S
=
s_0(q_1,q_2,q_3)\,\mathbf I
+s_1(q_1,q_2,q_3)\,\mathbf E
+s_2(q_1,q_2,q_3)\,\mathbf E^2\,.
\label{eq:isotropic-E-representation}
\end{align}
The stress-free condition and a Taylor expansion about $\mathbf E=\mathbf0$ give, to the orders that can contribute through $O(\epsilon^2)$,
\begin{equation}
\begin{aligned}
s_0(q_1,q_2,q_3)
&=
\lambda q_1+a q_1^2+bq_2+O(\epsilon^3),
\\
s_1(q_1,q_2,q_3)
&=
2\mu+cq_1+O(\epsilon^2),
\\
s_2(q_1,q_2,q_3)
&=
d+O(\epsilon)\,.
\label{eq:isotropic-scalar-expansions}
\end{aligned}
\end{equation}
Consequently,
\begin{align}
\mathbf S
={}&
\lambda q_1\,\mathbf I+2\mu\,\mathbf E
+a q_1^2\,\mathbf I+b q_2\,\mathbf I
+c q_1\,\mathbf E+d\,\mathbf E^2
+O(\epsilon^3)\,.\label{eq:general-quadratic-isotropic-S}
\end{align}
There are two first-order Lam\'e constants, $\lambda$ and $\mu$, and four independent quadratic constants, $a$, $b$, $c$, and $d$. 

To first order, \eqref{eq:general-quadratic-isotropic-S} reduces to
\begin{align}
\mathbf S^{(1)}
=
\lambda(\tr\mathbf E)\mathbf I+2\mu\mathbf E\,,
\label{eq:first-order-isotropic-S}
\end{align}
which is the ordinary isotropic linear elastic law. Its tangent tensor at $\mathbf E=\mathbf0$ has major symmetry. Hence isotropy removes any linear odd modulus in three dimensions, in agreement with the classification of linear Cauchy elasticity~\citep{YavariGoriely2025}.

To identify the hyperelastic restriction at the next order, substitute \eqref{eq:general-quadratic-isotropic-S} into \eqref{eq:work-one-form-E}. The identities
\begin{align}
\mathbf I:\dd\mathbf E=\dd q_1\,,
\qquad
\mathbf E:\dd\mathbf E=\frac12\dd q_2\,,
\qquad
\mathbf E^2:\dd\mathbf E=\frac13\dd q_3
\label{eq:differentials-invariants}
\end{align}
give us
\begin{equation}
\begin{aligned}
\boldsymbol{\Omega}
=
\lambda q_1\,\dd q_1+
\mu\,\dd q_2+
 a q_1^2\,\dd q_1+
 b q_2\,\dd q_1+
\frac{c}{2}q_1\,\dd q_2+
\frac{d}{3}\,\dd q_3
+O(\epsilon^3)
=
\dd \psi
+
{\eta}{q_1}\,\dd q_2+O(\epsilon^3)\,,
\label{eq:quadratic-work-decomposition}
\end{aligned}
\end{equation}
where we have introduced the \textit{isotropic nonlinear odd coefficient} $\eta$ and
\begin{align}
\psi
&=
\frac{\lambda}{2}q_1^2+
\mu q_2+
\frac{a}{3}q_1^3+
 b q_1 q_2+
\frac{d}{3}q_3\,,
\label{eq:local-cubic-potential}\\
\eta
&:=\frac{c}{2}-b
=\frac{1}{2}
\left.
\left(
\frac{\partial s_1}{\partial q_1}
-
2\frac{\partial s_0}{\partial q_2}
\right)
\right|_0\,.
\label{eq:eta-nonhyperelastic}
\end{align}
It follows that
\begin{align}
\dd\boldsymbol{\Omega}
=
{\eta}\,\dd q_1\wedge\dd q_2
+O(\epsilon^2)\,,
\label{eq:quadratic-curvature}
\end{align}
where the remainder denotes a two-form whose coefficient functions are $O(\lVert\mathbf E\rVert^2)$. Therefore, the constitutive expansion is hyperelastic through quadratic order if and only if
\begin{align}
c=2b\,,
\qquad\text{or equivalently}\qquad
\eta=0\,.
\label{eq:quadratic-hyperelastic-condition}
\end{align}
At this order a hyperelastic material has three independent quadratic constants, whereas a general isotropic Cauchy elastic material has four.  A convenient decomposition is
\begin{align}
\mathbf S
=
\frac{\partial \psi}{\partial\mathbf E}
+
2\eta(\tr\mathbf E)\mathbf E
+O(\epsilon^3)\,.
\label{eq:quadratic-S-decomposition}
\end{align}
The nonlinear odd coefficient $\eta$ is the first nonlinear obstruction to a strain-energy potential. The same conclusion can be read from the tangent modulus
\begin{align}
\mathbb  C_{ijkl}(\mathbf E)
:=
\frac{\partial S_{ij}}{\partial E_{kl}}\,,
\label{eq:strain-dependent-tangent}
\end{align}
which, for the quadratic constitutive expansion, gives
\begin{align}
\mathbb C_{ijkl}(\mathbf E)
-
\mathbb C_{klij}(\mathbf E)
=
2\eta
\left(
\delta_{kl}E_{ij}-\delta_{ij}E_{kl}
\right)+O(\epsilon^2)\,.
\label{eq:quadratic-major-skew}
\end{align}

In the hyperelastic case ($\eta=0$), the cubic part of the strain energy in~\eqref{eq:local-cubic-potential} recovers the invariant expansion introduced by Brillouin~\cite{Brillouin1925} and its equivalent Green-strain form in Murnaghan~\cite{Murnaghan1951}. Using the convention of Destrade and Ogden~\cite{DestradeOgden2013}, the Murnaghan constants $l,m,n$ multiply the cubic terms $\tfrac13(l+2m)i_1^3-2mi_1i_2+ni_3$, where $i_1=q_1$, $i_2=(q_1^2-q_2)/2$, and $i_3=\det\mathbf E=(q_1^3-3q_1q_2+2q_3)/6$ are the principal invariants of $\mathbf E$. Substitution into this cubic energy and comparison with~\eqref{eq:local-cubic-potential} give the coefficients of the quadratic stress in~\eqref{eq:general-quadratic-isotropic-S}:
\[
a=l-m+\frac{n}{2},\qquad
b=m-\frac{n}{2},\qquad
c=2m-n=2b,\qquad
d=n.
\]

\subsubsection{Saint Venant--Kirchhoff material and its odd extension.}
The Saint Venant--Kirchhoff strain-energy density per unit reference volume is quadratic in the Green strain. The energy and second Piola--Kirchhoff stress are
\begin{align*}
\psi_{\mathrm{SVK}} &= \frac{\lambda}{2}q_1^2+\mu q_2,\qquad
\mathbf S_{\mathrm{SVK}}
=\frac{\partial\psi_{\mathrm{SVK}}}{\partial\mathbf E}
=\lambda q_1\mathbf I+2\mu\mathbf E.
\end{align*}
Thus $a=b=c=d=0$ exactly, and the corresponding Murnaghan constants are $l=m=n=0$.

The simplest possible isotropic odd system with symmetric stress adds a single quadratic term to the Saint Venant--Kirchhoff law. Following~\eqref{eq:quadratic-S-decomposition}, we take
\begin{align*}
\mathbf S &= \lambda q_1\mathbf I+2(\mu+\eta q_1)\mathbf E,\qquad
a=b=d=0,\qquad c=2\eta.
\end{align*}
This leaves the Lam\'e moduli unchanged and introduces the obstruction $\eta=c/2-b$ at the lowest strain order permitted by isotropy. The work one-form and its exterior derivative are
\begin{align*}
\boldsymbol\Omega &= \mathbf S:\dd\mathbf E
=\dd\psi_{\mathrm{SVK}}+\eta q_1\,\dd q_2,\\
\dd\boldsymbol\Omega &= \eta\,\dd q_1\wedge\dd q_2.
\end{align*}
For $\eta\neq0$, the law is non-hyperelastic, it is a true Ericksen system (true type-II Edelen). For $\mu>0$, define, in a neighbourhood of the reference state,
\begin{align*}
\phi &= 1+\frac{\eta}{\mu}q_1,\qquad
\psi_{\mathrm{Er}}=\mu q_2+
\lambda\int_0^{q_1}\frac{t}{1+(\eta/\mu)t}\,\dd t.
\end{align*}
Then $\boldsymbol\Omega=\phi\,\dd\psi_{\mathrm{Er}}$ exactly. At $\eta=0$, $\phi=1$ and $\psi_{\mathrm{Er}}=\psi_{\mathrm{SVK}}$.

For a counterclockwise rectangular cycle $\Gamma$ in the $(e_1,e_2)$-plane with fixed principal directions, $e_3=0$, and Green-strain side lengths $A,B$ measured from the origin, Stokes' theorem gives
\begin{align*}
W_\Gamma
&=\oint_\Gamma\boldsymbol\Omega
=\eta\int_0^A\int_0^B 2(e_2-e_1)\,\dd e_2\,\dd e_1
=\eta AB(B-A).
\end{align*}

\subsubsection{Second-order expansion of Ericksen's material.}
We consider a smooth, compressible, \emph{isotropic} Ericksen material whose reference configuration is \emph{stress free}, so that $\mathbf S(\mathbf0)=\mathbf0$, where $\mathbf S=\mathbf S(\mathbf E)$.
Using the invariants~(\ref{eq:E-invariants}),
isotropy allows the two scalar generating potentials to be written as $\phi=\phi(q_1,q_2,q_3)$ and $\psi=\psi(q_1,q_2,q_3)$. 
The stress-work one-form per unit reference volume and the corresponding stress are
\begin{equation}
\begin{aligned}
&\boldsymbol\Omega_E=\phi\,\dd\psi=\mathbf S:\dd\mathbf E,\quad \mathbf S=\phi\frac{\partial\psi}{\partial\mathbf E}
=\phi\left(\frac{\partial\psi}{\partial q_1}\mathbf I
+2\frac{\partial\psi}{\partial q_2}\mathbf E
+3\frac{\partial\psi}{\partial q_3}\mathbf E^2\right).
\end{aligned}
\label{eq:ericksen-two-potentials-E}
\end{equation}
To obtain the quadratic expansion, let $|_0$ denote evaluation at $(q_1,q_2,q_3)=(0,0,0)$ and define
\begin{equation}
\begin{aligned}
&\phi_0=\left.\phi\right|_0,\quad
\phi_i=\left.\frac{\partial\phi}{\partial q_i}\right|_0,\quad
\phi_{ij}=\left.\frac{\partial^2\phi}{\partial q_i\partial q_j}\right|_0,\\
&\psi_0=\left.\psi\right|_0,\quad
\psi_i=\left.\frac{\partial\psi}{\partial q_i}\right|_0,\quad
\psi_{ij}=\left.\frac{\partial^2\psi}{\partial q_i\partial q_j}\right|_0,\\
&\psi_{ijk}=\left.\frac{\partial^3\psi}{\partial q_i\partial q_j\partial q_k}\right|_0,
\qquad i,j,k\in\{1,2,3\}.
\end{aligned}
\label{eq:ericksen-potential-derivatives}
\end{equation}
and no summation is implied for repeated indices. Equation~\eqref{eq:ericksen-two-potentials-E} gives $\mathbf S(\mathbf0)=\phi_0\psi_1\mathbf I$, so the assumed stress-free condition is precisely
\begin{equation}
\phi_0\psi_1=0.
\label{eq:ericksen-stress-free-potentials}
\end{equation}
The terms that can contribute to the stress through quadratic order are obtained from
\begin{equation}
\begin{aligned}
&\phi=\phi_0+\phi_1q_1+\tfrac12\phi_{11}q_1^2+\phi_2q_2+O(\epsilon^3),\\
&\psi=\psi_0+\psi_1q_1+\tfrac12\psi_{11}q_1^2+\psi_2q_2
+\tfrac16\psi_{111}q_1^3+\psi_{12}q_1q_2+\psi_3q_3+O(\epsilon^4).
\end{aligned}
\label{eq:ericksen-isotropic-potential-jets}
\end{equation}
Differentiating the second series and multiplying by the first, using $\phi_0\psi_1=0$, gives
\begin{equation}
\begin{aligned}
&\mathbf S=\lambda q_1\mathbf I+2\mu\mathbf E
+a q_1^2\mathbf I+b q_2\mathbf I+cq_1\mathbf E+d\mathbf E^2+O(\epsilon^3),
\end{aligned}
\label{eq:ericksen-general-quadratic-S}
\end{equation}
where $\lambda,\mu$ are the infinitesimal Lam\'e moduli and $a,b,c,d$ are the four quadratic coefficients in~\eqref{eq:general-quadratic-isotropic-S}. Explicitly, all six coefficients are determined by the potentials through
\begin{equation}
\begin{aligned}
&\lambda=\phi_0\psi_{11}+\phi_1\psi_1,\qquad
\mu=\phi_0\psi_2,\\
&a=\tfrac12\phi_0\psi_{111}+\phi_1\psi_{11}+\tfrac12\phi_{11}\psi_1,\\
&b=\phi_0\psi_{12}+\phi_2\psi_1,\quad c=2\phi_0\psi_{12}+2\phi_1\psi_2,\quad d=3\phi_0\psi_3.
\end{aligned}
\label{eq:ericksen-general-quadratic-coefficients}
\end{equation}
The quadratic obstruction to hyperelasticity defined in~\eqref{eq:eta-nonhyperelastic} becomes
\begin{equation}
\eta=\frac c2-b=\phi_1\psi_2-\phi_2\psi_1.
\label{eq:ericksen-quadratic-obstruction}
\end{equation}
For the usual case $\phi_0\neq0$, the absence of initial stress  gives $\psi_1=0$, so all terms containing $\psi_1$ disappear and $\eta=\phi_1\psi_2=(\phi_1/\phi_0)\mu$. Note that if, in addition, $\phi_1\psi_2=0$, the leading non-hyperelastic contribution may occur at higher order. The degenerate branch $\phi_0=0$ has $\mu=0$ and is  a material with zero infinitesimal shear stiffness.

\paragraph{Second-order expansion of the  particular Ericksen material.} As an example, we consider the particular case given by~\eqref{eq:ericksen},
the required invariant and potential expansions with $J=\sqrt{I_3}>0$ are
\begin{equation}
\begin{aligned}
&I_2=3+4q_1+2q_1^2-2q_2,\\
&\log J=q_1-q_2+\tfrac43q_3+O(\epsilon^4),\\
&\phi=1+\frac{4m}{3}q_1+O(\epsilon^2),\\
&\psi=\mu q_2+\tfrac{\lambda}{2}q_1^2-\lambda q_1q_2-\tfrac{4\mu}{3}q_3+O(\epsilon^4),
\end{aligned}
\label{eq:ericksen-neo-Hookean-jets}
\end{equation}
and we identify the constants as follows:
\begin{equation}
\begin{aligned}
& a=\frac{4m}{3}\lambda,\quad b=-\lambda,\ c=-2\lambda+\frac{8m}{3}\mu,\quad d=-4\mu,\quad \eta=\frac{4m}{3}\mu=\frac{4m}{3}\mu.
\end{aligned}
\label{eq:ericksen-neo-Hookean-quadratic-coefficients}
\end{equation}
The linear elasticity tensor therefore has the same Lam\'e moduli for every $m$, whereas $m$ changes the quadratic non-hyperelastic coefficient $\eta$. 

\subsubsection{Second-order expansion of a type-III Edelen material.}
For a smooth, isotropic type-III Edelen material with a stress-free reference state, the three potentials $\phi$, $\psi$, and $\chi$ give
\begin{equation}
\begin{aligned}
&\boldsymbol\Omega=\phi\,\dd\psi+\dd\chi,\qquad
\mathbf S=\phi\frac{\partial\psi}{\partial\mathbf E}+\frac{\partial\chi}{\partial\mathbf E},\\
&\phi_0\psi_1+\chi_1=0.
\end{aligned}
\label{eq:edelen-III-stress-and-natural-state}
\end{equation}
Using the same type of expansion as before, we obtain the quadratic stress law~\eqref{eq:general-quadratic-isotropic-S}, with
\begin{equation}
\begin{aligned}
&\lambda=\phi_0\psi_{11}+\phi_1\psi_1+\chi_{11},\qquad
\mu=\phi_0\psi_2+\chi_2,\\
&a=\tfrac12\phi_0\psi_{111}+\phi_1\psi_{11}+\tfrac12\phi_{11}\psi_1+\tfrac12\chi_{111},\\
&b=\phi_0\psi_{12}+\phi_2\psi_1+\chi_{12},\\
&c=2\phi_0\psi_{12}+2\phi_1\psi_2+2\chi_{12},\qquad
 d=3\phi_0\psi_3+3\chi_3.
\end{aligned}
\label{eq:edelen-III-quadratic-coefficients}
\end{equation}
The derivative notation is that of~\eqref{eq:ericksen-potential-derivatives}, extended to $\chi$.
The isotropic nonlinear odd coefficient is
\begin{equation}
\eta=\frac c2-b=\phi_1\psi_2-\phi_2\psi_1.
\label{eq:edelen-III-quadratic-obstruction}
\end{equation}
Thus $\chi$ contributes to the elastic coefficients but cancels from the obstruction, consistently with $\dd\boldsymbol\Omega=\dd\phi\wedge\dd\psi$. Unlike the regular Ericksen case, the stress-free condition does not require $\psi_1=0$, since $\chi_1$ can cancel $\phi_0\psi_1$.

\paragraph{Second-order expansion of Carroll's material.}
For Carroll's type-III material, the exact potentials in~\eqref{eq:carroll-edelen-potentials} have the expansions
\begin{equation}
\begin{aligned}
&\phi=\lambda\left(q_1-q_2\right)+O(\epsilon^3),\\
&\psi=3+q_1-\tfrac12q_2+\tfrac12q_3+O(\epsilon^4),\\
&\chi=\mu q_2-\tfrac{4\mu}{3}q_3+O(\epsilon^4).
\end{aligned}
\label{eq:carroll-potential-expansions-E}
\end{equation}
Indentification gives
\begin{equation}
\begin{aligned}
&a=0,\quad b=-\lambda,\quad c=-\lambda,\quad d=-4\mu,\quad \eta=\tfrac\lambda2.
\end{aligned}
\label{eq:carroll-quadratic-coefficients}
\end{equation}
The quadratic stress is therefore
\begin{equation}
\begin{aligned}
&\mathbf S=\lambda q_1\mathbf I+2\mu\mathbf E-\lambda q_2\mathbf I
-\lambda q_1\mathbf E-4\mu\mathbf E^2+O(\epsilon^3).
\end{aligned}
\label{eq:carroll-quadratic-S}
\end{equation}
Thus Carroll's parameter $\lambda$ and $\mu$ are  the infinitesimal  Lam\'e moduli, while $\lambda/2$ measures the quadratic departure from hyperelasticity.

\subsubsection{Work during a cycle in strain space.}

Let $e_1$, $e_2$, and $e_3$ be  the principal Green strains, namely the eigenvalues of the
Green strain tensor $\mathbf E$.  With fixed principal directions and stretches $\lambda_i=\sqrt{1+2e_i}$, a closed cycle in the $(e_1,e_2)$-plane lifts to a closed pure-stretch deformation cycle. For $e_3=0$, consider the counterclockwise
rectangular cycle of side lengths $A,B$ with vertices $(0,0)$, $(A,0)$, $(A,B)$, and $(0,B)$.
\begin{align}
\dd q_1\wedge\dd q_2
=
2(e_2-e_1)\,\dd e_1\wedge\dd e_2\,.
\label{eq:dt-dq-principal}
\end{align}
For small positive side lengths $A,B$, Stokes' theorem gives
\begin{align}
W_{\Gamma}
=
\eta AB(B-A)
+O\left((|A|+|B|)^4\right)\,.
\label{eq:quadratic-cycle-work}
\end{align}
\subsection{There is no linear isotropic odd elasticity}
\label{subsec:material-symmetries}

One of the greatest challenges of the theory of elasticity is constructing constitutive laws that faithfully represent a material's elastic properties, while keeping the number of free fitting parameters to a minimum.
One such fundamental property of a given material that its constitutive law must respect is its class of \textit{material symmetries}: what are all the ways (in theory) that we can reorient the body such that its elastic response is indistinguishable from its original orientation?  The collection of all such re-orientations, or transformations, naturally gives rise to the structure of a group, the \textit{symmetry group of a material}.  

The largest possible  group is the \textit{orthogonal group} $\mathrm O(d)$, consisting of all rotations and reflections of space.  Considering a homogeneous, compressible, objective Cauchy elastic material with no body torque and no couple stress, the material symmetry group $\mathcal G \leq \mathrm O(d)$ consists of exactly the transformations $\mathbf Q \in \mathcal G$, such that
\begin{equation}
\widehat{\mathbf S}(\mathbf Q^{\mathsf{T}}\mathbf C\mathbf Q)
=
\mathbf Q^{\mathsf{T}}\,\widehat{\mathbf S}(\mathbf C)\,\mathbf Q\,,
\label{eq:material-symmetry}
\end{equation}
for all symmetric, positive-definite tensors $\mathbf C$.

Within this setting, \textit{isotropy} means $\mathcal G=\mathrm O(d)$ (see Appendix~\ref{app:confusing} for a discussion on other definitions of isotropy in physics). For the linearization of a smooth stress-free law, the representation theorem~\cite{gurtinShortProofRepresentation1974} (see Appendix~\ref{app:odd-isotropy}) gives
\begin{equation}
    \bar{\mathbf S}^{(1)}(\mathbf E)
    =
    \lambda (\tr \mathbf E) \mathbf I
    +
    2\mu \mathbf E \,.\label{lame2}
\end{equation}
Therefore, in \textit{any} dimension, \textit{any} isotropic linear Cauchy elastic material with no body torque is defined via a fourth-order elasticity tensor with Lam\'e form \eqref{lame} or \eqref{lame2} and therefore automatically possesses major symmetry. 

A second, less commonly discussed class of material symmetry is \textit{hemitropy}; invariance with respect to pure rotations, or proper orthogonal tensors, $\mathcal G = \mathrm{SO}(d)$.  A likely reason for the lack of discussion regarding hemitropic materials is due to their equivalence to isotropic materials in three dimensions, as pointed out by Antman~\cite{antmanNonlinearProblemsElasticity2005}:
\begin{prop}
    \label{prop:hemitropy-isotropy}
    For the simple constitutive map $\mathbf S(\mathbf C)$ in three dimensions, invariance under $\mathrm{SO}(3)$ implies invariance under $\mathrm O(3)$.
\end{prop}

\begin{figure}
    \centering
    \includegraphics[width=0.8\linewidth]{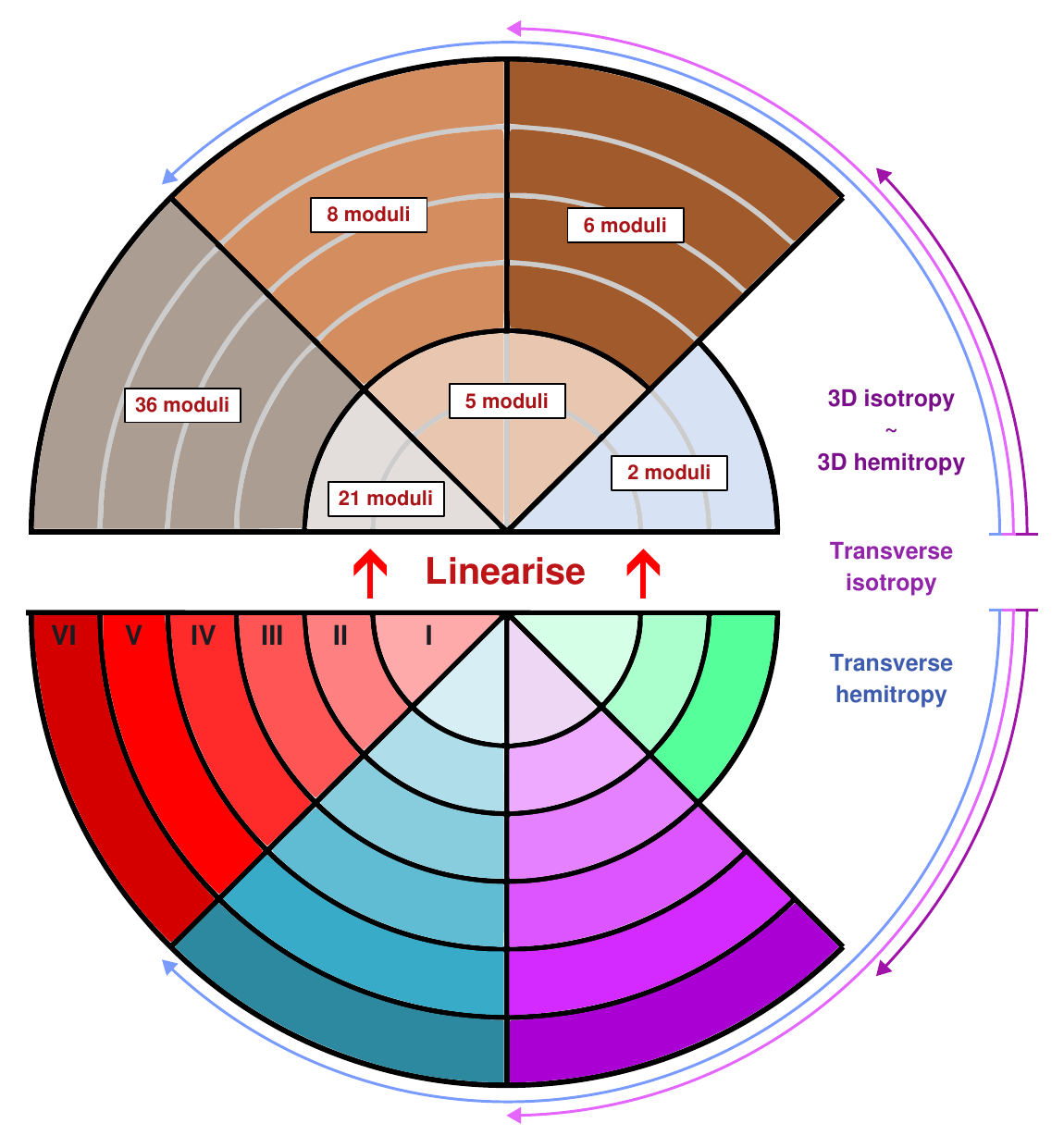}
    \caption{Depending on symmetry class and Edelen type, different numbers of moduli  (top) or functions (bottom) are needed to describe a material in three-dimensional elasticity. The general anisotropic theory of linear Cauchy elasticity has 36 moduli whereas linear Green materials have 21 moduli.}
    \label{Fig-sym}
\end{figure}

\begin{proof}
Suppose that \eqref{eq:material-symmetry} holds for all $\mathbf Q \in\mathrm{SO}(3)$.  Given $\bar{\mathbf Q} \in\mathrm{O}(3)$, then either $\bar{\mathbf Q} \in\mathrm{SO}(3)$ for which \eqref{eq:material-symmetry} holds by definition, or $-\bar{\mathbf Q} \in\mathrm{SO}(3)$, giving
\begin{equation}
\widehat{\mathbf S}(\bar{\mathbf Q}^{\mathsf{T}}\mathbf C\bar{\mathbf Q})
=
\widehat{\mathbf S}((-\bar{\mathbf Q})^{\mathsf{T}}\mathbf C(-\bar{\mathbf Q}))
=
(-\bar{\mathbf Q})^{\mathsf{T}} \widehat{\mathbf S}(\mathbf C) (-\bar{\mathbf Q})
=
\bar{\mathbf Q}^{\mathsf{T}} \widehat{\mathbf S}(\mathbf C) \bar{\mathbf Q} \,.
\end{equation}
Thus \eqref{eq:material-symmetry} holds for all $\bar{\mathbf Q} \in\mathrm{O}(3)$ and the material is isotropic.
\end{proof}
This lack of distinction between hemitropy and isotropy in three dimensions (which holds for any dimension $d\geq 3$) has led to the two terms often being used synonymously in the literature, with presentations of hemitropic materials sometimes being falsely attributed as isotropic.   The distinction between isotropy and hemitropy may seem pedantic but is fundamental. The two notions are different, and it becomes abundantly clear when considering materials in two dimensions.  We see this immediately from seeing that the proof for Proposition~\ref{prop:hemitropy-isotropy} fails if we replace $\mathrm O(3)$ and $\mathrm{SO}(3)$ with $\mathrm O(2)$ and $\mathrm{SO}(2)$, respectively.  Namely, if we take $\mathbf Q \in \mathrm O(2)\setminus\mathrm{SO}(2)$, then $\det(-\mathbf Q) = \det(-\mathbf I)\det(\mathbf Q)=1\cdot(-1)= -1$, and thus $-\mathbf Q \not\in \mathrm{SO}(2)$.   In particular, nonzero $K$ in the symmetric planar odd law is incompatible with full $\mathrm O(2)$ isotropy; it is allowed by $\mathrm{SO}(2)$ hemitropy.  In three dimensions, anisotropic linear Cauchy elasticity can still lack major symmetry; only the isotropic linear case is excluded. 
The possible classes of materials according to their symmetry group are shown in Fig.~\ref{Fig-sym}.

While the above discussion concerns Cauchy elastic materials subject to no body torque, the same conclusions arise when considering the case of the most general form of an elasticity tensor that has only right-minor symmetry (the starting point for deriving the odd elastic constitutive law).  In Appendix~\ref{app:odd-isotropy} we show that, regardless of dimension, the isotropic odd elasticity tensor takes the Lam\'e form \eqref{lame}.  However, in the case of hemitropy, in two dimensions the odd elasticity tensor is given by \eqref{odd}.

This raises an important point regarding the modeling of active materials more generally and how one goes about choosing the correct symmetry class that such materials should belong to.  Often behaviors designated as ``active'' in a system have an associated chirality.  This is especially true of odd elasticity where the odd moduli both give rise to effects that necessarily break mirror symmetries within the material. By definition, reflectional symmetry is the enemy of chirality: the two cannot coexist, and therefore we should take great care in the constitutive modeling of active solids, so as not to exclude these effects in our theory by preemptively imposing too restrictive a class of symmetries. Conversely, some new behaviors found in elastic materials may be due to their anisotropy rather than their oddness and should not be directly compared to isotropic materials.
Therefore, we conclude that the properties of odd elastic materials is as much a consequence of the material not being maximally symmetric (i.e. isotropic), as it is not being derivable from a strain-energy density.

\subsection{Normal stresses in simple shear}
\label{subsec:simple-shear}

Normal stresses arising in response to transverse shear have been described as a \textit{``hallmark of odd elasticity''}~\cite{binyshMoreLessUnpercolated2026}. Such stresses also occur in ordinary nonlinear hyperelasticity. Their order in the shear amplitude, sign under reversal, and dependence on material symmetry are essential to the comparison. We distinguish a normal-stress response linear in shear, permitted by planar hemitropy and a non-potential law, from the typical quadratic normal-stress difference of an isotropic nonlinear solid with nonzero shear stress. We restrict attention to symmetric force stress, with no body torque or couple stress.

\begin{figure}
    \centering
    \includegraphics[width=0.8\linewidth]{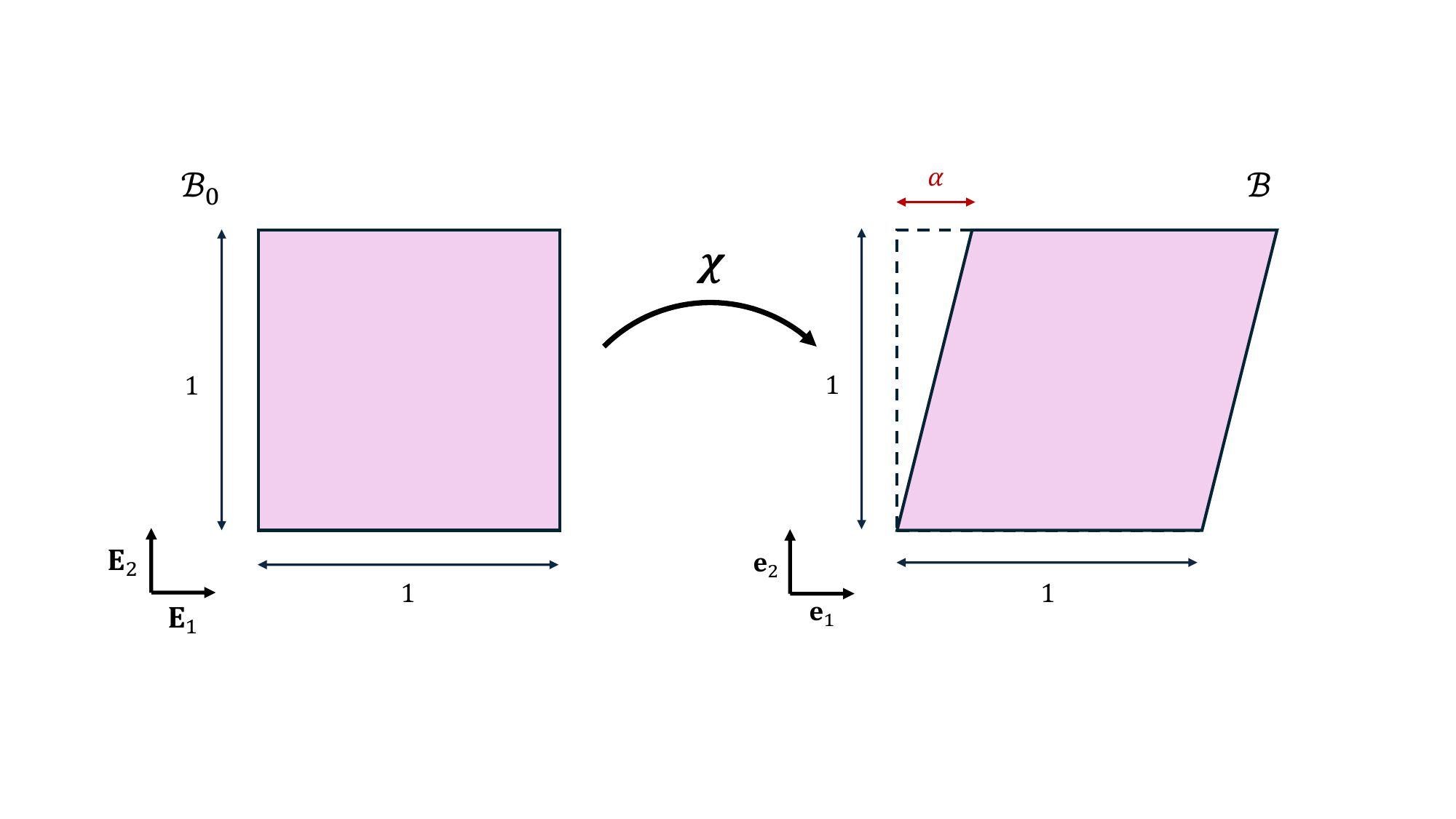}
    \caption[Simple shear of a unit block]{Schematic of unit block being deformed from an unstressed reference configuration $\mathcal B_0$ to a simply sheared configuration $\mathcal B$, as described by the simple shear motion $\boldsymbol \chi$.  The bases $\{\mathbf E_i\}$ and $\{\mathbf e_i\}$ are the Cartesian orthonormal bases associated with $\mathcal B_0$ and $\mathcal B$, respectively.  Here we take $\mathbf E_i = \mathbf e_i$ for $i=1,2,3$.}
    \label{fig:simple-shear}
\end{figure}

Consider a unit elastic cube in an unstressed reference configuration $\mathcal{B}_0$, described  with respect to a right-handed Cartesian system of coordinates, $\mathbf{X}= X_i \mathbf{E}_i$. The cube undergoes a simple shear, as shown in Figure~\ref{fig:simple-shear}, in a plane orthogonal to the $\mathbf E_3$-direction (pointing out of the page towards the reader).  The current (deformed) configuration $\mathcal{B}$ is also described with respect to the same right-handed Cartesian system of coordinates, $\mathbf{x}= x_i \mathbf{E}_i$, with material points $\mathbf{X}$ related to their current positions through the motion $\mathbf{x}=\boldsymbol{\chi}(\mathbf{X})$ as follows:
\begin{equation}
    x_1 = X_1 + \alpha X_2 \,,
    \qquad
    x_2 = X_2 \,,
    \qquad
    x_3 = X_3 \,.
    \label{eq:simple-shear-motion}
\end{equation}
The deformation gradient $\mathbf{F}$, left Cauchy--Green tensor $\mathbf B = \mathbf F \mathbf F^{\mathsf{T}}$ and linear strain tensor $\boldsymbol \varepsilon = \sym \mathbf H$ are:
\begin{align}
    \mathbf{F} 
    &= \Grad \mathbf x 
    = \mathbf I + \mathbf H
    = \mathbf I + \alpha \mathbf{e}_1 \otimes \mathbf{e}_2 \,, 
    \\
    \mathbf B 
    &= 
    \mathbf I + 
    \alpha  
    \left( 
        \mathbf{e}_1 \otimes \mathbf{e}_2 + \mathbf{e}_2 \otimes \mathbf{e}_1 
    \right) 
    + \alpha^2 \mathbf{e}_1 \otimes \mathbf{e}_1 \,,
    \\
    \boldsymbol \varepsilon
    &= \frac{\alpha}{2} 
    \left( \mathbf{e}_1 \otimes \mathbf{e}_2 
    + 
    \mathbf{e}_2 \otimes \mathbf{e}_1 \right) \,.
    \label{eq:simple-shear-linear-strain}
\end{align}
We note that $J=\det\mathbf F=1$ (the deformation is \textit{isochoric}).

\paragraph{Linear Cauchy elasticity.}
We first consider a three-dimensional linear Cauchy elastic material with constitutive law \eqref{eq:odd-linear-law}, subject to different degrees of material symmetry.  Namely, we consider an isotropic material $\mathbb C_{ijkl}^{(1)}$, a transversely isotropic material $\mathbb C_{ijkl}^{(2)}$ ($\mathrm O(2)$-invariance about the $\mathbf e_3$-axis), and a transversely hemitropic material $\mathbb C_{ijkl}^{(3)}$ ($\mathrm{SO}(2)$-invariance about the $\mathbf e_3$-axis).  The elasticity tensors in question take the following forms, with $\mathbb C_{ijkl}^{(2)}$ and $\mathbb C_{ijkl}^{(3)}$ most easily presented in Voigt notation:\footnote{The Voigt stress vector is $(\sigma_{11},\sigma_{22},\sigma_{33},\sigma_{23},\sigma_{13},\sigma_{12})^{\mathsf T}$ and the strain vector is $(\varepsilon_{11},\varepsilon_{22},\varepsilon_{33},2\varepsilon_{23},2\varepsilon_{13},2\varepsilon_{12})^{\mathsf T}$. Matrix multiplication uses these work-conjugate engineering shear strains. In the matrices below, $\kappa_\perp$ is an in-plane dilation parameter, $c_{13},c_{31},c_{33},\mu_\parallel,K_\parallel$ are independent transverse parameters, and $\mu$ is chosen equal to the isotropic shear modulus for comparison.}
\begin{gather}
    \mathbb  C_{ijkl}^{(1)}
    =
    \lambda\,\delta_{ij}\delta_{kl}
    +
    \mu
    \left(
        \delta_{ik}\delta_{jl}
        +
        \delta_{il}\delta_{jk}
    \right)\,, 
    \\
    [\mathbb C^{(2)}_{I J}] 
    =
    \begin{bmatrix}
        \kappa_\perp+\mu & \kappa_\perp-\mu & c_{13} & 0 & 0 & 0 \\
        \kappa_\perp-\mu & \kappa_\perp+\mu & c_{13} & 0 & 0 & 0 \\
        c_{31} & c_{31} & c_{33} & 0 & 0 & 0 \\
        0 & 0 & 0 & \mu_\parallel & 0 & 0 \\
        0 & 0 & 0 & 0 & \mu_\parallel & 0 \\
        0 & 0 & 0 & 0 & 0 & \mu
    \end{bmatrix} \,,
    \quad
    [\mathbb C^{(3)}_{I J}] 
    =
    \begin{bmatrix}
        \kappa_\perp+\mu & \kappa_\perp-\mu & c_{13} & 0 & 0 & K \\
        \kappa_\perp-\mu & \kappa_\perp+\mu & c_{13} & 0 & 0 & -K \\
        c_{31} & c_{31} & c_{33} & 0 & 0 & 0 \\
        0 & 0 & 0 & \mu_\parallel & K_\parallel & 0 \\
        0 & 0 & 0 & -K_\parallel & \mu_\parallel & 0 \\
        -K & K & 0 & 0 & 0 & \mu
    \end{bmatrix} \,.
\end{gather}
Assuming a small amount of shear, $\left|\alpha\right|\ll1$, the stresses resulting from the deformation \eqref{eq:simple-shear-motion} are
\begin{equation}
    [\boldsymbol \sigma^{(1)}] 
    =
    [\boldsymbol \sigma^{(2)}]
    =
    \alpha
    \begin{bmatrix}
        0 & \mu & 0 \\
        \mu & 0 & 0 \\
        0 & 0 & 0
    \end{bmatrix}\,,
    \quad
    [\boldsymbol \sigma^{(3)}]
    =
    \alpha
    \begin{bmatrix}
        K & \mu & 0 \\
        \mu & -K & 0 \\
        0 & 0 & 0
    \end{bmatrix}\,.
\end{equation}
We therefore see that through imposing isotropy, either in the full three dimensional case or in the plane of shear (analogous to 2 dimensional isotropy), the normal stresses generated in response to shear vanish to first order, while for the case of transverse hemitropy (analogous to two dimensional hemitropy), the normal stresses persist and are of the exact form observed in \eqref{eq:shear-mode-law}.
This should come as no surprise since this effect at leading order is necessarily chiral; the sign of the normal stresses depends on the direction of shear.  Therefore, imposing reflectional symmetry kills these effects.

However, we also note that in order to observe such an effect to leading order, we necessarily require a material that is not derivable from a strain-energy density (i.e. a non-hyperelastic Cauchy material), since major symmetry of the elasticity tensor would require $K=0$.

\paragraph{Nonlinear elasticity.}
Finite simple shear of an isotropic solid with nonzero shear stress necessarily produces a normal-stress difference. For example, take the compressible neo-Hookean material \eqref{eq:ericksen} with $m=0$. The Doyle--Ericksen formula \eqref{eq:hyperelastic}, the stress transformation \eqref{eq:S-from-sigma-general}, and $J=1$ give

\begin{equation}
    \boldsymbol \sigma = \mu(\mathbf B -\mathbf I)\,,
    \qquad
    [\boldsymbol \sigma]
    =
    \mu
    \begin{bmatrix}
        \alpha^2 & \alpha & 0 \\
        \alpha & 0 & 0 \\
        0 & 0 & 0
    \end{bmatrix} \,.
\end{equation}
Thus $\sigma_{11}=\mu\alpha^2$ for $\mu\neq0$. More generally, an objective isotropic Cauchy elastic material with symmetric stress satisfies
\begin{equation}
\sigma_{11}-\sigma_{22}=\alpha\sigma_{12}.
\label{eq:isotropic-simple-shear-universal}
\end{equation}
This follows directly from \eqref{eq:3d-isotropic-sigma} and the displayed $\mathbf B$: $(B^2)_{11}-(B^2)_{22}=\alpha(B^2)_{12}$, as also holds for $\mathbf B$ and $\mathbf I$. The relation does not require hyperelasticity, but isotropy  guarantees the relation for any shear plane. It is the simple-shear normal-stress relation associated with the Poynting effect. A zero shear stress is a degenerate exception to a nonzero normal-stress difference.

A consistent quadratic calculation must retain the Green-strain correction:
\begin{equation}
\mathbf E=\boldsymbol\varepsilon+\frac{\alpha^2}{2}\mathbf e_2\otimes\mathbf e_2,
\qquad q_1=\frac{\alpha^2}{2},\qquad
q_2=\frac{\alpha^2}{2}+O(\alpha^4).
\label{eq:simple-shear-exact-green-strain}
\end{equation}
Substitution in \eqref{eq:general-quadratic-isotropic-S} gives
\begin{equation}
\mathbf S=2\mu\boldsymbol\varepsilon
+\frac{(\lambda+b)\alpha^2}{2}\mathbf I
+\mu\alpha^2\mathbf e_2\otimes\mathbf e_2
+d\boldsymbol\varepsilon^2+O(\alpha^3).
\label{eq:simple-shear-quadratic-S}
\end{equation}
Since $J=1$, pushing forward by $\boldsymbol\sigma=\mathbf F\mathbf S\mathbf F^{\mathsf T}$ yields
\begin{equation}
[\boldsymbol\sigma]=
\begin{bmatrix}
\dfrac{\alpha^2}{4}(2\lambda+2b+d+8\mu)&\alpha\mu&0\\
\alpha\mu&\dfrac{\alpha^2}{4}(2\lambda+2b+d+4\mu)&0\\
0&0&\dfrac{\alpha^2}{2}(\lambda+b)
\end{bmatrix}+O(\alpha^3).
\label{eq:simple-shear-quadratic-sigma}
\end{equation}
In particular, $\sigma_{11}-\sigma_{22}=\mu\alpha^2+O(\alpha^3)$, consistently with \eqref{eq:isotropic-simple-shear-universal}. For the neo-Hookean values $b=-\lambda$ and $d=-4\mu$, this reduces to the exact stress displayed above through quadratic order. The coefficient $\eta=c/2-b$ cannot be identified from this single shear path alone; cyclic loading with at least two independent strain controls is needed to detect non-exact work.

\subsection{Connection to Berry phase}
\label{subsec:berry-phase}
In general,  a \textit{geometric phase}  (including the Berry phase in quantum mechanics), is a quantity accumulated when a system is transported around a closed path in a space of states or parameters, even though it returns to its initial state at the end of the cycle \cite{Berry1984,Simon1983}. The accumulated quantity depends not merely on the initial and final states, which coincide, but on the path followed between them. Geometrically, one introduces a one-form that measures the infinitesimal accumulation along a path; its integral around a closed loop gives the corresponding holonomy. The exterior derivative of this one-form defines a \textit{curvature}, and Stokes' theorem expresses this holonomy as the flux of this curvature through any surface bounded by the loop.

In view of the previous discussion it should be clear that Cauchy materials are naturally connected to such geometric phases (see more details in \cite{YavariGoriely2025}). Indeed, the stress-work one-form $\boldsymbol{\Omega}$ assigns an infinitesimal mechanical work to every infinitesimal displacement in strain space.  For a general Cauchy material, $\boldsymbol{\Omega}$ is not exact and the accumulated work depends on the path followed through strain space.
Therefore, the work one-form plays the role of a connection on the manifold of strains, while its exterior derivative $\dd\boldsymbol{\Omega}$ plays the role of a curvature. Let $q^1$ and $q^2$ parameterize a two-dimensional constitutive subspace and write
\begin{align}
\boldsymbol{\Omega}
=
\mathcal A_1(q^1,q^2)\,\dd q^1
+
\mathcal A_2(q^1,q^2)\,\dd q^2\,.
\label{eq:generic-connection}
\end{align}
Then
\begin{align}
\dd\boldsymbol{\Omega}
=
\left(
\frac{\partial\mathcal A_2}{\partial q^1}
-
\frac{\partial\mathcal A_1}{\partial q^2}
\right)
\dd q^1\wedge\dd q^2\,.
\label{eq:generic-curvature}
\end{align}
If a closed deformation cycle $\Gamma$ bounds an oriented surface $\Sigma$ in this subspace, Stokes' theorem gives
\begin{align}
W_{\Gamma}
=
\oint_{\Gamma}\boldsymbol{\Omega}
=
\int_{\Sigma}\dd\boldsymbol{\Omega}\,.
\label{eq:stokes-work}
\end{align}
Thus the work over a cycle measures the flux of the constitutive curvature through the enclosed region. Reversing the cycle reverses its orientation and hence the sign of the work.

Adding an exact form $\dd f$ to $\boldsymbol{\Omega}$ changes the work between two distinct endpoints by $f$ evaluated at those endpoints, but leaves both $\dd\boldsymbol{\Omega}$ and every closed-cycle integral unchanged. Adding a hyperelastic term is therefore invisible to closed-cycle work, although it changes stresses and open-path work and is not a physical equivalence of constitutive laws.

For the quadratic isotropic theory, choose $q^1=q_1$ and $q^2=q_2$. Up to an exact differential, \eqref{eq:quadratic-work-decomposition} reads
\begin{align}
\boldsymbol{\Omega}_{\mathrm{nh}}
=
{\eta}\,q_1\,\dd q_2\,,
\qquad
\dd\boldsymbol{\Omega}_{\mathrm{nh}}
=
{\eta}\,\dd q_1\wedge\dd q_2\,.
\label{eq:quadratic-geometric-phase}
\end{align}
We conclude that the nonlinear odd  coefficient $\eta$  determines the leading curvature in invariant coordinates. Since $q_2$ is quadratic in $\mathbf E$, the pulled-back two-form has coefficients linear in $\mathbf E$ and vanishes at the reference state; $q_1,q_2$ are not independent smooth coordinates there.

\section{Conclusion}
\label{sec:conclusion}

The question addressed here is not whether odd elasticity is useful; it clearly is, and the recent constructions and experiments are a welcome addition to the broad range of elastic phenomena in passive and active systems. Rather, the question is whether such behaviors require a new mechanics. The answer is negative. Odd elasticity is best understood as a particular linear, constrained, planar reduction of Cauchy elasticity. The apparent conflict with ordinary elasticity appears only when one insists on using the linear theory of elasticity, when strain-energy potentials are assumed from the outset and active forces or couples are omitted.

Odd elasticity is most naturally placed within the hierarchy of rational continuum mechanics rather than interpreted as an exception to its balance laws. The familiar planar law is a highly reduced linear constitutive model. Its $K$-term can coexist with a symmetric Cauchy stress and belongs to linear Cauchy elasticity, whereas its $A$-term produces an antisymmetric stress and must be balanced by an active torque required by angular-momentum balance. Rewriting an active stress as a deformation-dependent body force in the linear-momentum equation changes the representation of the force but does not make this rotational mechanics disappear. A symmetric-stress reformulation is possible only with consistent changes to forces, moments, boundary loading, and power. In theories with independent rotations, retaining asymmetric force stress and couple stress can be the natural choice.

The three-dimensional theory exposes the limitation of conclusions based solely on linearization. Isotropy forces the tangent modulus at an unstressed reference state to have the ordinary major-symmetric Lam\'e form, so there is no three-dimensional isotropic linear odd modulus. Nevertheless, exact isotropic Cauchy elasticity is not restricted to hyperelasticity. An objective isotropic material can have symmetric Cauchy stress, no body torque, no couple stress, and full balances of linear and angular momenta, while its stress-work one-form remains non-exact.  Cauchy elasticity is therefore richer than both its hyperelastic subclass and the linear odd-elastic reductions used in two dimensions. 

Finally, it is important to emphasize that active solids are, in general, considerably richer than the linear constitutive picture suggested by odd elasticity. Active processes arise from internal mechanisms that consume energy and may generate forces, contractions, changes of local reference configuration, anisotropy, and couplings to additional biochemical or physical fields. Accordingly, they can be represented at the continuum level through either active body forces, active stresses, active strains, active fibers, or active metrics, and these descriptions are not in general equivalent \cite{goriely2017five}. In particular, an active stress need not be linear in the deformation, but may depend nonlinearly on the deformation itself and on additional internal variables controlling the activity.  This observation is especially important when combined with the general theory of nonlinear Cauchy elasticity \cite{YavariGoriely2025}.  

An unexplored area is  active solids whose internal constituents possess independent rotations. For these systems, a natural next step is to retain rotational microstructure explicitly. Micropolar or Cosserat theories introduce independent microrotation, body couples, and couple stresses, and thereby provide a systematic setting for active torques that cannot be represented completely by a polar Cauchy continuum~\citep{Eringen1999,EremeyevLebedevAltenbach2013}. Such systems offer further opportunities for nonlinear active-material modeling.

\section*{Copyright}
This preprint is licensed under the \href{https://creativecommons.org/licenses/by/4.0/}{Creative Commons Attribution International licence (CC BY NC ND)}.

For the purpose of open access, the authors have applied a CC BY public copyright licence to any author accepted manuscript arising from this submission.

\section*{Use of AI}
The authors used ChatGPT and Codex (OpenAI) to assist with literature searches, \LaTeX{} formatting, notation, grammar and spelling checks, and drafting this disclosure.  They were used to refine the vector diagram in Fig.~\ref{Fig-sym}, including a change of fonts. After the manuscript was drafted, the authors used OpenAI's Astra 6.2 model to review the mathematical derivations and flag possible errors and statements requiring qualification. Most of these were rather pedantic and did not require modifications but interestingly Astra identified that transverse isotropy may also require six potentials (from the original five that the authors identified previously). Obviously, the authors take full responsibility for the final manuscript (since it is our names on the paper, does it need saying?).

\bibliographystyle{unsrt}
\bibliography{ref}

\appendix

\section{Possibly confusing statements and terminology}\label{app:confusing}

Odd elasticity brings together ideas from active-matter physics, materials science, and continuum mechanics. These communities often use the same words for different constitutive assumptions, symmetry classes, or levels of description. The aim here is to provide a common language while retaining the physical distinctions that make the different descriptions useful. It should be clear that the purpose of the following discussion is not to criticize the development of odd elasticity, which has introduced interesting questions and applications that are very welcome from the perspective of continuum mechanics. Rather, in view of the interest in the topic, our aim here is to clarify some of the terminology and mechanical principles used in this literature, particularly where notions from continuum mechanics may have been lost in translation. We hope that placing these ideas within the broader framework of continuum mechanics will help reconcile the different viewpoints and provide a sound basis for further developments of the theory.
\noindent
In particular the following  statements  made within the literature of odd elasticity  require qualification:\\

\begin{enumerate}[topsep=0pt,leftmargin=*,listparindent=\parindent]
\item\textbf{A typical feature of odd elasticity is the presence of  normal stresses in shear.}

It has been stated that \textit{``Transversely shearing an isotropic lattice... generates normal stresses, the hallmark of odd elasticity.''}\cite{binyshMoreLessUnpercolated2026} As discussed in the main text, quadratic normal-stress differences are generic in isotropic nonlinear solids with nonzero shear stress and anisotropic hyperelastic laws can also give a linear normal response under a shear. The response linear in shear in a planar hemitropic material is a distinct constitutive signature; its absence from isotropic linear elasticity does not exclude nonlinear normal stresses: normal stresses are actually the hallmark of elasticity, odd or not.

\item{\textbf{Planar Isotropic odd elasticity includes four parameters}}

One of the main results of odd elasticity is that two-dimensional isotropic media have two additional parameters when compared with traditional linear elasticity. However, there is a possible unfortunate  confusion with the word  ``isotropy" taken to be   \textit{``Isotropy implies that the elastic modulus tensor remains unchanged
through a rotation of the coordinate system.''}~\cite{Scheibner2020}, which is a common definition in theoretical physics. However, as we saw, this is the definition of hemitropy not isotropy in continuum mechanics. The confusion arises both from the equivalence between hemitropy and isotropy in three dimensions and higher and the inconsistent use of the word ``isotropy" in physics where $\mathrm O(d)$-invariance is sometimes defined as \textit{full isotropy} and $\mathrm{SO}(d)$-invariance referred to as  \textit{isotropy} (or \textit{cylindrical isotropy} when $d=2$). With the full $\mathrm O(d)$ definition adopted here, a right-minor-symmetric linear isotropic tensor has no odd modulus.

\item \textbf{Odd elasticity violates conservation of energy.}

Scheibner et al.~\citep[p.~476]{Scheibner2020} write that
\textit{``in classical elasticity, energy conservation is assumed by demanding
that an elastic potential exists.''} Closely related statements throughout
the odd-elasticity literature associate the absence of a strain-energy density with a violation of energy conservation.

This statement confuses two distinct notions. The existence of a strain-energy density is a constitutive restriction defining
hyperelasticity; it is not equivalent to the balance of energy. A Cauchy
elastic material as developed by Cauchy himself may have a stress response that is not derivable from a
potential and may therefore perform nonzero work over a closed deformation cycle, while still satisfying the first law of thermodynamics. In an active material this distinction is particularly important because the mechanical
subsystem is thermodynamically open: energy may be supplied by batteries, chemical reactions, external fields, internal motors, or other degrees of
freedom that have been eliminated in the continuum description. Thus, the nonvanishing of work on a cyclic path
does not imply that energy has been created or destroyed. It means only
that the mechanical stress work is not the differential of a strain-energy function. A complete thermodynamic system must include the corresponding source or sink
of energy. The appropriate distinction is therefore between hyperelastic and non-hyperelastic constitutive behavior, not between energy-conserving and energy-violating materials.

\item \textbf{Odd elasticity involves non-reciprocal internal forces or violates Newton's third law.}

The odd-elasticity and active-matter literature frequently describes the underlying mechanics as involving \textit{``non-reciprocal interactions''}; an
especially explicit formulation appears in Poncet and Bartolo ~\citep{PoncetBartolo2022}, whose
catchy title refers to soft crystals that ``defy Newton's Third Law''. Similar
terminology is used in the review by Fruchart et al.~\citep{Fruchart2023}.

As discussed above, this terminology conflates two fundamentally different notions of reciprocity. For a continuum admitting a Cauchy stress tensor, Cauchy's postulate implies that $\mathbf{t}(\mathbf{x},-\mathbf{n})
=
-\mathbf{t}(\mathbf{x},\mathbf{n}).$
This can be interpreted as  the continuum expression of the local action-reaction property of
contact forces. Odd elasticity does not require this relation to fail. Indeed, the microscopic active-bond model of
Scheibner et al.~\citep{Scheibner2020} explicitly uses equal and opposite forces at the two ends of a bond. What fails in odd elasticity is instead
\emph{constitutive reciprocity}: the response of one deformation mode to
another is not the transpose of the reverse response associated with the failure of Maxwell--Betti reciprocity and the absence of a quadratic elastic potential.

An important distinction in mechanics is that between a \textit{conservation law} and a \textit{balance law}. In physics, linear momentum, angular momentum, and energy are often introduced (and taught) in the language of conservation, which can lead to the impression that any observed change in one of these quantities constitutes a violation of a fundamental principle. However, the conservation of these quantities is the exception, not the rule. Indeed, these quantities are governed by balance laws: their rate of change  is balanced by fluxes together with external sources and sinks. A conservation law is therefore a particular case of a balance law in which the relevant net source vanishes, for example for a closed system. Apparent violations  in reduced, effective, or open descriptions consequently do not imply a failure of mechanics or the discovery of new physics (as stated  in the popular press); they indicate that interactions with degrees of freedom or reservoirs omitted from the description provide the corresponding sources or sinks. This distinction is particularly important in active materials, where energy and momentum can be exchanged continuously with internal or external degrees of freedom. More precise use of the terminology would therefore help avoid attributing apparent violations of conservation laws to systems that in fact satisfy the appropriate balance laws.

\item \textbf{Odd elastic materials may violate objectivity.}

Fruchart et al. state that objectivity may be violated by odd elastic materials, for
example in the presence of a substrate: \textit{``Often, one also assumes that solid-body rotations do not induce stresses ... This assumption, sometimes called \textbf{objectivity}, is natural if the microscopic forces only depend on relative distances between points in the solid and not on the orientation of the solid in space. It can be violated, for instance, in the presence of a substrate''}.~\citep[p.~490]{Fruchart2023}

The presence of a substrate does not provide a mechanism for violating
objectivity and it may well be a case of incorrectly using a fundamental  term in mechanics. \textit{Objectivity} (equivalently, the \textit{Principle of Material Frame-Indifference}) is actually a simple but subtle notion. It states that constitutive equations
must be independent of the observer.  If an active body interacts with a substrate, the substrate introduces additional physical structure into the
constitutive model, such as a preferred direction $\mathbf a$. Then the response law is of the form $\boldsymbol{\sigma}
=
\widehat{\boldsymbol{\sigma}}(\mathbf F,\mathbf a)$ and  the objective constitutive requirement is
\begin{align}
    \widehat{\boldsymbol{\sigma}}
(\mathbf Q\mathbf F,\mathbf Q\mathbf a)
=
\mathbf Q
\widehat{\boldsymbol{\sigma}}(\mathbf F,\mathbf a)
\mathbf Q^T\,, \qquad \forall  \mathbf Q\in\mathrm{SO}(3)\,.
\end{align}
While it is true that the presence of a preferred physical structure
may break isotropy, spatial symmetry, or Galilean invariance of the reduced system, none of these is equivalent to violating objectivity.
Objectivity is a \textit{non-negotiable} fundamental requirement on the formulation of the constitutive equations without which a physical theory is meaningless.

Note that for a general Riemannian ambient space, global isometries need not exist; the corresponding requirement is covariance of the energy balance under arbitrary time-dependent spatial diffeomorphisms~\citep{MarsdenHughes1983,HuMa1977,Simo1988,Yavari2006}.

\item \textbf{Odd elasticity is claimed to be conceptually and physically distinct from existing generalized continuum theories, including Cosserat or other established continuum theories.}

Scheibner et al.~\citep{Scheibner2020}, while acknowledging that
established continuum mechanics theories can accommodate additional microscopic
degrees of freedom, state that
\textit{``there exist other continuum theories, such as Cosserat elasticity,
that account for additional microscopic degrees of freedom, e.g.\
rotation, but these generalizations are conceptually and physically
distinct from odd elasticity.''}

This distinction is difficult to maintain once odd elasticity is placed
within a general continuum-mechanical framework. Odd elasticity is a
linear constitutive theory and should therefore be obtainable, when
physically admissible, as the small-deformation limit of an appropriate
nonlinear theory. In particular, the case with symmetric Cauchy stress
is a special case of linear Cauchy elasticity, whereas the more general
case involving an antisymmetric stress can be obtained from a continuum
with active torques. 

For example, in the two-dimensional case with $A=0$ (the stress is symmetric), the constitutive law is a particular linear Cauchy elastic law without major symmetry. When $A\neq0$, the asymmetric stress requires an additional mechanism in
the angular-momentum balance; this mechanism can be represented naturally
within a micropolar or micro-Cauchy theory through active torques acting on
the microstructure.  Under suitable constraints and linearization, the
general odd-elastic constitutive law is then recovered.

The physical applications and microscopic active realizations introduced in the modern odd-elasticity literature are certainly new, but the underlying constitutive mathematics is not. Linear elastic laws without
major symmetry have been considered in mechanics for many decades, and
non-hyperelastic Cauchy materials with path-dependent stress work were
studied systematically well before the introduction of the terminology
``odd elasticity''. In particular, the possibility, for symmetric strain and stress to have non-zero work on closed loops in strain spaces
is part of the established theory of Cauchy elasticity and was discussed,
among others, by Green and Naghdi~\citep{GreenNaghdi1971} and later in the
Darboux classification of Cauchy elastic materials by
Edelen~\citep{Edelen1977}. What is novel in odd elasticity is therefore not
the mathematical possibility of non-major-symmetric elastic response or
closed-cycle work itself, but its application to active materials,
together with particular microscopic mechanisms and experimental
realizations.

\item \textbf{Cauchy elasticity is characterized by the solid having the same dimension as the space in which it lives.}

\noindent
Fruchart et al.~\citep[p.~494]{Fruchart2023} describe {Cauchy elasticity}
as a theory \textit{``in which the solid has the same dimension as the space it
lives in.''}

This is not the defining characteristic of Cauchy elasticity. Cauchy elasticity is a constitutive theory in which stress is prescribed as a. function of deformation without requiring that it derive from a
strain-energy density. Its essential distinction from hyperelasticity is
constitutive, not dimensional. A full-dimensional Cauchy continuum is a
common setting, but dimensional reduction is a separate geometric issue,
and lower-dimensional theories of rods, shells, membranes, and surfaces
may be derived from three-dimensional continuum theories. Likewise, the
relevant distinction between Cauchy and micropolar continua is the presence
of additional independent microstructural degrees of freedom and associated
couple interactions, not simply the dimension of the body relative to the
ambient space. The statement therefore conflates the geometry of a
particular continuum model with its constitutive structure.

\end{enumerate}

\section{The general isotropic odd elasticity tensor}
\label{app:odd-isotropy}

We show that an isotropic fourth-order odd elasticity tensor takes the Lam\'e form
\begin{equation}
    \label{eq:lame-appendix}
    \mathbb  C_{ijkl}
    =
    \lambda\,\delta_{ij}\delta_{kl}
    +
    \mu
    \left(
        \delta_{ik}\delta_{jl}
        +
        \delta_{il}\delta_{jk}
    \right)\,,
\end{equation}
for $d\geq2$ under full $\mathrm O(d)$ invariance. Therefore, no linear isotropic odd modulus exists under these assumptions.  Note that in this appendix, repeated indices are not implicitly summed over.

Consider the components of the elasticity tensor with respect to a Cartesian basis $\{\mathbf e_i \}$, denoted $\mathbb C_{ijkl}$, and such that the tensor has right-minor symmetry, $\mathbb C_{ijkl}=\mathbb C_{ijlk}$.  By isotropy, we have that
\begin{equation}
    \mathbb C_{ijkl} = \sum_{m,n,p,q}Q_{im}Q_{jn}Q_{kp}Q_{lq} \mathbb C_{mnpq}
\end{equation}
for all orthogonal $\mathbf Q = \sum_{i,j}Q_{ij} \mathbf e_i \otimes \mathbf e_j$. Taking
\begin{equation}
    \mathbf{Q}_0 = \sum_{i} \epsilon_i \mathbf e_i \otimes \mathbf e_i \,,
    \qquad \text{where} \qquad
    \epsilon_i = \pm 1 \,,
\end{equation}
we find that $\mathbb C_{ijkl}$ must satisfy
\begin{equation}
    \mathbb C_{ijkl}
    =
    \epsilon_i \epsilon_j \epsilon_k \epsilon_l \mathbb C_{ijkl} \,.
\end{equation}
Therefore, since nonzero elements of $\mathbb C_{ijkl}$ must be such that $\epsilon_i \epsilon_j \epsilon_k \epsilon_l = 1$ for any choice of the $\epsilon_m$'s, they must be of one of the following forms:
\begin{equation}
    \label{eq:element-classes1}
    \mathbb C_{iijj} \,, \quad
    \mathbb C_{ijij} =
    \mathbb C_{ijji} \,, \quad
    \text{or} \quad
    \mathbb C_{iiii} \,. \quad
\end{equation}
Note that distinct indices $i\neq j$ can be switched by application of
\begin{equation}
    \mathbf Q_1^{(ij)} 
    =
    \mathbf e_i \otimes \mathbf e_j
    +
    \mathbf e_j \otimes \mathbf e_i
    +
    \sum_{k\not\in\{i,j\}} \mathbf e_k \otimes \mathbf e_k \,.
\end{equation}
We therefore obtain that $\mathbb C_{ijkl}$ must have major symmetry, since
\begin{equation}
    \mathbb C_{iijj} = \mathbb C_{jjii} \,,
    \qquad (i\neq j)
\end{equation}
and also left-minor symmetry, since
\begin{equation}
    \mathbb C_{ijij} = \mathbb C_{ijji} = \mathbb C_{jiij} \,. \qquad (i\neq j)
\end{equation}
Furthermore, by application of $\mathbf Q_1^{(ij)}$, we find that
\begin{equation}
    \mathbb C_{iiii}=\gamma\,, 
\end{equation}
for all $i$.  We note that we also have
\begin{equation}
    \mathbb C_{ijij} = \mu 
    \qquad \text{and} \qquad
    \mathbb C_{iijj} = \alpha
\end{equation}
for all $i\neq j$, by the following argument.  Consider the fixed indices $i\neq j$ and $k\neq l$.  There are three distinct cases:
\begin{enumerate}
    \item $i=k$ and $j=l$.  Then $\mathbb C_{ijij}=\mathbb C_{klkl}$ and $\mathbb C_{iijj}=\mathbb C_{kkll}$ trivially.
    \item One of the indices is the same with the others different.  Without loss of generality (using the major and minor symmetry properties derived above), we take $i=k$ and $j\neq l$.  Then application of $\mathbf Q_1^{(jl)}$ gives $\mathbb C_{ijij}=\mathbb C_{klkl}$ and $\mathbb C_{iijj}=\mathbb C_{kkll}$.
    \item None of the indices are equal.  Then application of $\mathbf Q_1^{(ik)}$ followed by $\mathbf Q_1^{(jl)}$ gives $\mathbb C_{ijij}=\mathbb C_{klkl}$ and $\mathbb C_{iijj}=\mathbb C_{kkll}$.
\end{enumerate}
Finally application of 
\begin{equation}
    \mathbf Q_2 = 
    \frac{1}{\sqrt{2}} ( \mathbf e_1 \otimes \mathbf e_1 + \mathbf e_2 \otimes \mathbf e_2 )
    +
    \frac{1}{\sqrt{2}} ( \mathbf e_2 \otimes \mathbf e_1 - \mathbf e_1 \otimes \mathbf e_2 )
    +
    \sum_{k\geq 3} \mathbf e_k \otimes \mathbf e_k
\end{equation}
gives
\begin{equation}
    \mu = \mathbb C_{1212} = \frac{\mathbb C_{1111} - \mathbb C_{1122}}{2}
    = \frac{\gamma-\alpha}{2} \,.
\end{equation}
Thus $\gamma=\alpha+2\mu$. Setting $\lambda=\alpha$ gives $\mathbb C_{iiii}=\lambda+2\mu$, $\mathbb C_{iijj}=\lambda$, and $\mathbb C_{ijij}=\mu$ for $i\neq j$, which is precisely the Lam\'e form \eqref{eq:lame-appendix}.

\end{document}